\documentclass{aastex61}
\usepackage{lineno}
\usepackage{xspace}
\usepackage{soul}
\usepackage{color}
\usepackage{graphicx}
\usepackage{booktabs}
\usepackage{csquotes}

\usepackage{longtable}

\newcommand{\Fermi}{\emph{Fermi}\xspace}

\shorttitle{Intrinsic Rates of Gamma-Ray Bursts}
\shortauthors{Burns}

\begin{document}
\AuthorCallLimit=999
\title{Intrinsic Rates of Gamma-Ray Bursts}

\author[0000-0002-2942-3379]{Eric Burns}
\affiliation{Department of Physics \& Astronomy, Louisiana State
University, Baton Rouge, LA 70803, USA}
\email{ericburns@lsu.edu}

\begin{abstract}
Gamma-ray bursts (GRBs) are the most luminous events in the universe. Study of these extreme events has advanced our understanding of gravity, particle acceleration, dense matter, stellar evolution, and the origin of heavy elements. We utilize a holistic approach to calculate the range of local on-axis rates of GRB subpopulations. Forward models are normalized to the \Fermi-GBM flux distributions, and are kept only if they also match samples of redshifts, luminosities, and peak energies, and respect the rates of supernovae and neutron star mergers measured by other surveys. Above $5\times10^{49}$~erg~s$^{-1}$ we find local volumetric rates of 0.045--0.56~Gpc$^{-3}$~yr$^{-1}$ for collapsars, 0.017--0.89~Gpc$^{-3}$~yr$^{-1}$ for merger-origin long GRBs, and 0.34--4.5~Gpc$^{-3}$~yr$^{-1}$ for short GRBs from neutron star mergers. The total rates, including low-luminosity events, are far less certain. For collapsars this is 1.9--290~Gpc$^{-3}$~yr$^{-1}$ above $5\times10^{46}$~erg~s$^{-1}$, limited by the small sample of nearby faint bursts, and for short GRBs the upper end is set only by the gravitational-wave merger rate. We also provide rates of ultra-long GRBs and magnetar giant flares, collimation-corrected rates, and rates for structured jet models.
\end{abstract}
\keywords{Gamma-ray bursts (629), Gamma-ray astronomy (628), Luminosity function (942), Magnetars (992), Gravitational wave sources (677)}

\section{Introduction} \label{sec:intro} 
Gamma-ray bursts (GRBs) are fast, high-energy transients produced by some of the most extreme events in the universe \citep{1973ApJ...182L..85K,2015PhR...561....1K}. Most GRBs arise from ultrarelativistic jets powered by central engines which convert gravitational energy into kinetic energy, typically through accretion of material with high angular momentum onto a compact object and a dynamo effect \citep[e.g.][]{1999ApJ...518..356P,1999ApJ...526..152F}. GRBs typically have three phases. The first is prompt emission, a burst of gamma-rays from the jet with durations of $\sim$0.01--10{,}000~s \citep{2016ApJ...829....7L,2020ApJ...893...46V}. The interaction of this jet with surrounding material produces a shock front which releases synchrotron radiation across the electromagnetic spectrum, called afterglow \citep{1997ApJ...476..232M}. Lastly, many GRBs involve explosions and opaque plasmas, followed by a thermal transient \citep{2006ARA&A..44..507W,2020LRR....23....1M}. 

The most commonly detected GRBs are collapsars, the core-collapse of rapidly rotating massive stars. This origin is confirmed via long GRBs being followed by broad-lined stripped envelope supernovae and by their strong preference for originating in regions of low metallicity \citep[Ic-BL;][]{1993ApJ...405..273W,2005A&A...443..643Y,2017AdAst2017E...5C}. Others are powered by neutron star mergers, here referring to binary neutron star and neutron star-black hole mergers \citep{1986ApJ...308L..43P,1989Natur.340..126E}. Evidence for this origin includes a subset originating in quiescent host galaxies \citep{2022ApJ...940...57N}, substantial offsets from their host galaxies \citep{2022ApJ...940...56F,2022MNRAS.515.4890O} and low circumburst densities \citep{2015ApJ...815..102F}, caused by the natal kicks of the supernovae that formed the neutron stars (or black hole) and long delay times from star formation \citep{2006ApJ...648.1110B,2022ApJ...940L..18Z}. This has been directly confirmed via gravitational wave detection and characterization \citep{2017ApJ...848L..13A,2017ApJ...848L..14G,2017ApJ...848L..15S}, which has led to confirmation that the associated thermal signature of these GRBs is a kilonova \citep{1998ApJ...507L..59L,2010MNRAS.406.2650M,2017ApJ...851L..21V}, powered by the radioactive decay of heavy elements. 

Few GRBs have direct confirmation of physical origin. As such, the descriptive definition of GRB is still appropriate to use, rather than assigning it specifically to events which arise from ultrarelativistic jets from stellar-mass central engines. Then, GRBs also encompass relativistic tidal disruption events (TDEs) and magnetar giant flares (MGFs). TDEs occur when a star comes close enough to a black hole to be tidally disrupted and form an accretion disk \citep{1988Natur.333..523R}. In some circumstances this can power a relativistic jet which can release a prompt GRB signature and emit X-rays for weeks to months later \citep{2011Natur.476..421B,2020NewAR..8901538D}. Magnetars are extremely magnetized neutron stars \citep{1992ApJ...392L...9D}. Their starquakes, analogous to earthquakes, result in X-ray and soft gamma-ray flares under a second in duration \citep{2008A&ARv..15..225M}. The most powerful of these are MGFs, which occur rarely \citep{1979Natur.282..587M}. In nearby galaxies only the short initial spike is visible, so they appear as short GRBs \citep[e.g.][]{2021Natur.589..211S,2024Natur.629...58M}.

GRBs are typically classified phenomenologically. Long GRBs have prompt durations greater than $\sim$2~s, while short GRBs do not \citep{1993ApJ...413L.101K}. It has long been assumed that the vast majority of long GRBs arise from collapsars and that the vast majority of short GRBs arise from neutron star mergers. As the duration populations overlap there is some possible contamination of physical progenitors across the 2~s threshold \citep{2020ApJ...893...46V,2013ApJ...764..179B,2021NatAs...5..917A,2021NatAs...5..911Z}. Further, magnetar giant flares make up about 2\% of the \Fermi-GBM short GRB sample and identified ultra-long GRBs about 0.5\% of the long sample. Simple calculations predict negligible rates of relativistic TDEs in the GBM sample; they are not considered here.

There are additional limitations to this classification scheme. There are now of order 10 clearly long GRBs with a merger origin with at least one compact remnant (neutron star or black hole), inferred from deep limits on supernova emission, kilonova detections, and host galaxy properties \citep{2026arXiv260726133L,2026arXiv260920787Y}. These may arise from neutron star mergers \citep{2025ApJ...984...77G}, or from neutron star-white dwarf or black hole-white dwarf mergers \citep{1999ApJ...520..650F,2007MNRAS.374L..34K,2018A&A...619A..53T}. Additionally, ultra-long GRBs with durations beyond $\sim$1000~s cannot be produced by collapsar engines \citep{2025ApJ...986..185F}, but are still tied to massive star origins given associated supernova(-like) emission \citep{2015Natur.523..189G}. These may be related to luminous fast blue optical transients \citep{2026arXiv260707819V,2025ApJ...982L..47V} or superluminous supernovae \citep{2019A&A...624A.143K}, with suggested physical origins including the merger of a black hole with a stripped star \citep{1998ApJ...502L...9F,2022ApJ...932...84M,2026MNRAS.545f2019N}, a TDE involving a white dwarf and an intermediate mass black hole \citep{2011ApJ...743..134K,2014ApJ...794....9M,2026arXiv260223299Y}, and other options \citep[e.g.][]{2016ApJ...833..110I}. 

There are also low luminosity versions of many of these subpopulations, including collapsars \citep{2007ApJ...662.1111L,2015ApJ...812...33S} and neutron star mergers \citep{2017ApJ...848L..14G,2018ApJ...863L..34B,2023A&A...680A..45S,2025MNRAS.544.3158H}. Relativistic and collimated prompt emission is only visible for on-axis events due to Doppler beaming \citep{1997ApJ...487L...1R}. Are these low-luminosity events just mildly off-axis events \citep{2015MNRAS.450.3549S,2019MNRAS.485.1435H}? Or are they intrinsically weaker or failed jets \citep{2011ApJ...739L..55B,2018MNRAS.479..588G}? 

Some nearby low luminosity collapsars appear to be weaker versions of their bright cosmological sample, while others appear to be consistent with shock breakout \citep{1998Natur.395..663K,2006Natur.442.1008C}. There are also X-Ray Flashes (XRFs) which resemble GRBs but have a greater proportion of energy in X-rays than gamma-rays \citep{2001grba.conf...16H,2005ApJ...629..311S,2008ApJ...679..570S}. These may be shock breakout events, dirty fireballs where baryon contamination prevents full ultrarelativistic velocities \citep{1999ApJ...513..656D}, or off-axis events \citep{2002ApJ...571L..31Y}. Einstein Probe is providing the modern sample of these events \citep[e.g.][]{2025ApJ...986L...4H,2026ApJ..1006L..36S,2026ApJ..1007L...9R,2025ApJ...993L..37O} which will hopefully provide robust understanding of physical origin. Ic-BL supernovae are now routinely detected by optical surveys \citep{2020ApJ...904...35P}, with similar preferences to low metallicity regions like long GRBs \citep{2020ApJ...892..153M}. Even when accounting for collimation-corrected long GRB rates, there are many more Ic-BL supernovae \citep{2023ApJ...953..179C}. Are all Ic-BL supernovae exploded by jets? Are some failed jets \citep{2026ApJ..1002..194O}, which may be neutrino sources \citep{2001PhRvL..87q1102M}? How do these relate to low-luminosity long GRBs, and X-ray flashes? 

Key measures of GRB subpopulations are their rates and rate evolution, which is of interest both in identifying the physical origin of phenomenological populations as well as many other areas of astrophysics \citep{2014ARA&A..52..415M,2022LRR....25....1M,2022ApJ...932...10G}. All of the known and discussed progenitors are rare systems, providing unique information for understanding stellar evolution and compact object formation. Measuring rates and comparing with expectations is a path towards determining physical origins. 

Neutron star mergers and MGFs are the two known origins of heavy (r-process) elements \citep{1974ApJ...192L.145L,2021RvMP...93a5002C,2025ApJ...984L..29P}. How often do these populations occur? How do their rates evolve over cosmic time? What is their yield distribution? Neutron star mergers are generally thought to dominate, but to occur later in the universe than MGFs and often outside of their host galaxies, delaying (or preventing) their inclusion into new solar systems \citep{2019ApJ...875..106C}. Radiogenic heating from the decay of primordial uranium and thorium has kept the interior of Earth molten \citep{2011NatGe...4..647K}, which may affect habitability and evolution via plate tectonics and maintaining Earth's magnetic field \citep{2014Icar..243..274F,2015ApJ...806..139U,2016GGG....17.1885F,2018MNRAS.481.5146B,2019RvMP...91b1002L,2020ApJ...903L..37N}. Human life depends on iodine and bromine, both r-process elements \citep{zimmermann2009iodine,2024PhLB..85839028E}. Then, mapping the rates of these sources may place constraints on when Earth-like planets and life-like us could evolve \citep{2015MNRAS.454.1811B,2025ApJ...991L..39C,2025arXiv250709778B}. 

Neutron star mergers are canonical multimessenger sources, producing loud gravitational wave and bright electromagnetic emission. Studies of these events provide unique insight into the equation of state of dense matter \citep{2017ApJ...850L..19M,2018PhRvL.121p1101A,2020LRR....23....4B}. Neutron star mergers are standard sirens with distance determined by general relativity \citep{1986Natur.323..310S,2017Natur.551...85A}. While other systematics exist \citep[e.g. the inclination-distance correlation;][]{2020PhRvL.125t1301C}, the one expected to remain with next generation facilities is the instrumental calibration, which can be quantified and improved over time \citep{2020CQGra..37v5008S}. GRBs are the brightest counterpart. Future GW-GRB populations will enable precision cosmology throughout the universe \citep{2022A&A...665A..97R}. Therefore, the rate and rate evolution of neutron star mergers is key to informing the design of future detectors.

Rates are therefore the subject of many papers \citep[as an incomplete sampling:][]{2010MNRAS.406.1944W,2012ApJ...749...68S,2013MNRAS.428..167H,2014MNRAS.444...15H,2014ApJ...783...24L,2015ApJ...806...44P,2015ApJS..218...13Y,2015MNRAS.448.3026W,2016A&A...594A..84G,2016A&A...587A..40P,2021A&A...649A.166P}. However, the identification of new subpopulations and new external information from optical and gravitational wave surveys warrants one more such paper. We here utilize this new information to map GRB population rates with a holistic approach. Section~\ref{sec:data} describes the data and samples. Section~\ref{sec:models} describes the forward models and the variations we consider. Section~\ref{sec:gates} describes the tests each model must pass. Section~\ref{sec:results} gives the results, and we conclude in Section~\ref{sec:conclusion}.

Below we report Garwood confidence limits \citep{garwood1936}, being the exact Poisson limits tabulated by \citet{1986ApJ...303..336G}, at 95\% confidence unless otherwise stated. We default to the \citet{2020A&A...641A...6P} flat universe cosmological parameters, but vary cosmologies as detailed below.

\section{Data and Samples} \label{sec:data}
We utilize the large datasets of Fermi-GBM \citep{2009ApJ...702..791M}, Swift-BAT \citep{2004ApJ...611.1005G,2005SSRv..120..143B}, and Konus-Wind \citep{1995SSRv...71..265A}. GBM contains the largest GRB sample of any mission to date and sets the normalization of our rates work \citep{2020ApJ...893...46V}. Swift-BAT has the greatest redshift sample of any GRB monitor, and reaches GRBs at high redshift. Konus-Wind provides spectral measurements of bursts with redshift. 

\subsection{Fermi-GBM Flux Sample}
Our forward models are normalized to provide absolute rates by comparing predicted $\log N$--$\log P$ distributions to the observed ones. As is tradition, we treat short and long GRB classes separately \citep{1993ApJ...413L.101K}. For each burst we calculate a probability of belonging to the short or long class. The probability-weighted sums give the separate short and long distributions. For short GRBs we use the 64~ms peak flux timescale and for long GRBs the 1.024~s timescale. 

For most bursts we determine this probability via fitting two 2D lognormals to the classic duration vs spectral hardness distributions \citep[e.g.,][]{2017ApJ...848L..14G}. Duration is measured via $T_{90}$, the time it takes from the accumulation of 5\% to 95\% of the total burst fluence, calculated in energy space for Fermi-GBM. The spectral hardness is the ratio of the photon fluence from 50--300~keV over 10--50~keV for the time-integrated interval. Bursts where no catalog spectral fit is available (failures, or bursts too new for updates) are kept in the same fit, with the hardness marginalized. Bursts with known physical origins are assigned directly. As a result of this procedure, we expect most of the leakage of the short population into the long sample, and the reverse, to be modeled at the overall level. 

The forward models are calculated as all-sky rates. Fermi-GBM does not observe bursts which are occluded by the Earth for Fermi ($\sim$30\% of the time) or when its triggering is disabled, which occurs during transit of the South Atlantic Anomaly (SAA; $\sim$15\%) or within 10 minutes of a previous trigger \citep{2009ApJ...702..791M}. Earth occlusion is independent of the other effects. Deadtimes are not independent, as triggers cannot occur during SAA and triggers can occur within 10 minutes of an SAA entry. Constructing a base model for this effect, we calculate a global chance of GBM observing a burst at 59.0\%, which we account for in rates normalization.

Fermi-GBM triggers on-board in response to events which exceed the background count rate by a set significance in at least two detectors, making the trigger efficiency flux-dependent. For comparison of simulated vs observed $\log N$--$\log P$ we utilize short and long flux thresholds where the trigger efficiency is expected to be complete. We determine this by fitting $\rho_0$ for the short and long samples over a range of threshold values and identifying where an inferred drop is greater than the statistical noise of the sample size. For long GRBs this results in a fiducial value of 0.7~photons~s$^{-1}$~cm$^{-2}$ over the 50--300~keV triggering energy range. For short GRBs this gives a fiducial value of 3.5~photons~s$^{-1}$~cm$^{-2}$. As a check we varied the long threshold from 0.6 up to 1.0~photons~s$^{-1}$~cm$^{-2}$, and the short threshold from 3.3 to 4.0~photons~s$^{-1}$~cm$^{-2}$. This changes $\rho_0$ by at most 3\%.

\subsection{Swift-BAT}
The Swift mission is responsible for industrializing the study of GRB afterglows and capturing of redshift, enabling energetics distribution studies \citep{2004ApJ...611.1005G}. The discovery instrument is the Burst Alert Telescope (BAT) which provides arcminute scale localizations. BAT is a coded mask which has both a rate trigger like Fermi-GBM which then initiates a search for a point source in the image, and an image trigger which finds lower flux bursts on longer timescales. Swift can trigger about 78\% of the time \citep{2016ApJ...829....7L}. Bursts which occur near the center of the field of view illuminate the full detector array through the mask. The coded fraction declines with off-axis angle, and the field coded at 50\% or more covers 1.4~sr \citep{2005SSRv..120..143B}. Swift-BAT launched with 32{,}768 detectors. The count of active detectors has steadily declined over its decades in space. We model this as an exponential decline with an e-folding time of 14.2~yr. Over the mission this has lowered the exposure to the faintest bursts by a factor of 0.6. 

We model Swift-BAT detection of bursts by using the 15--150~keV peak flux on a 1~s timescale.  We determine a detection efficiency $\epsilon(P,f)$, with f the partial coding fraction, by simulation. Catalog lightcurves are scaled to a sampled peak flux, placed at a sampled position, given the measured background and number of active detectors, drawn as Poisson counts, and compared with the rate-trigger criteria of \citet{2014ApJ...783...24L}.  A rate trigger is confirmed when the image significance reaches 7; we estimate the image significance by scaling the rate significance by their ratio for real bursts near threshold, being $\sim$0.56. The 50\% detection flux is 0.35~photons~s$^{-1}$~cm$^{-2}$ for fully coded regions, 0.8 at half coding, and 2.9 at 10\% coding. Some analysis requires comparison with the total BAT trigger rate. Here we add back the empirical 17\% of on-board long GRBs which are image-only triggers.

Scaling this to all-sky equivalents, or the reverse, requires an effective sensitivity over a given area. With a flux limit of $P_0$ this can be calculated as 
\begin{equation}
\Omega_{\rm eff}(P_0) = \frac{1}{N(>P_0)} \int d\Omega \int_{P_0}^{\infty} \epsilon(P, f)\, \frac{dN}{dP}\, dP,
\label{eq:bat-omega}
\end{equation}
which is evaluated on the range of long GRB model $\log N$--$\log P$ distributions. With a 1.4~sr half-coded field of view, the simulation matches the sensitivity of the BAT catalog near launch with a flux normalization of $1.06 \pm 0.07$. This predicts 57.3 rate-triggered long GRBs per year against the 56.9 observed \citep{2016ApJ...829....7L}. 

When projecting the GBM flux for observed bursts with measured spectra into this band, and comparing with the BAT reported values, the GBM value is about 14\% higher. It is unclear if this is a true calibration mismatch, or arising from the limitation of using empirical GRB spectra, so we avoid the issue by multiplying every BAT flux threshold by 1.14 in our forward model comparisons.

\subsection{Subsamples}\label{sec:subsamples}
There are several sub-samples which are used to test the forward models or calibrate them.
\begin{itemize}
    \item \textbf{BAT6.} \citet{2012ApJ...749...68S} constructed a sample of 58 long GRBs above a BAT peak flux of 2.6~photons~s$^{-1}$~cm$^{-2}$. The selection criteria are independent of redshift. With the updates of \citet{2016A&A...587A..40P}, 56 have a measured redshift. We find peak luminosities for 55, all but one from Konus-Wind or \Fermi-GBM spectra, giving almost complete samples.
    \item \textbf{High redshift.} Over 20.3~yr of the BAT mission there are 18 BAT long GRBs with a known redshift of $z \ge 5$ and a peak flux of at least 0.6~photons~s$^{-1}$~cm$^{-2}$ in 15--150~keV. Because follow-up is incomplete, this is a lower limit on the true number. We scale this to all-sky by utilizing the above BAT coverage calculation, with the additional removal of the 7\% of BAT long bursts which occur within $46^\circ$ of the Sun. 
    \item \textbf{Low redshift.} \citet{2026arXiv260920787Y} and \citet{2026arXiv260726133L} compile samples of long bursts at low redshift to explore collapsar origin and merger-origin long GRBs, based on the presence or absence of a supernova. This sample is used both to constrain the low-luminosity end of the collapsar distribution, and to anchor the merger-origin long fraction. At $z \le 0.35$ it has eight collapsars and 12 merger-origin long GRBs. Three of the collapsars and at most three of the merger-origin bursts are below $5\times10^{49}$~erg~s$^{-1}$. GRB~060218 and GRB~100316D are collapsars, but we do not count them as collapsar GRBs (i.e., we do not assume they produced successful jets).
    \item \textbf{Ultra-long GRBs.} The survey-mode search of \citet{2016ApJ...829....7L} identified ten ultra-long GRBs in 8.7~yr of data after removing low-luminosity events, bursts with only late-time tails, and the expectation of one false positive. We also utilize the measurement of 17 ultra-long GRBs in 23~yr of Konus-Wind observations \citep[][private communication]{frederiks2019grb}. 
    \item \textbf{Peak Luminosity.} We construct larger peak luminosity samples by combining the Fermi-GBM \citep{2021ApJ...913...60P} and Konus-Wind samples \citep{2017ApJ...850..161T,2021ApJ...908...83T}. The GBM measurements are on 1.024~s and 64~ms for long and short GRBs, respectively. We augment these with more recent Konus-Wind reports in GCN circulars, and convert 16~ms to 64~ms peak flux based on the median ratio between them. 
    \item \textbf{Observed peak energies.} Most bursts do not have redshift information, but a large fraction have measured $E_{\rm peak}$. We use the largest such sample of these measurements, being the \Fermi-GBM fits to the peak spectrum \citep{2021ApJ...913...60P}, keeping those with a relative error on $E_{\rm peak}$ of at most 0.4 \citep{2013ApJS..208...21G}. We adopt approximate thresholds for fairly complete $E_{\rm peak}$ measurements, where using fainter bursts may introduce a bias. There are 846 long bursts above 3~photons~s$^{-1}$~cm$^{-2}$ on the 1.024~s timescale, 135 long bursts above the BAT6 threshold as measured by BAT, and 204 short bursts above 5~photons~s$^{-1}$~cm$^{-2}$ on the 64~ms timescale.
\end{itemize}

\subsection{External Constraints}
In addition to the GRB samples, we utilize information from other surveys. Collapsars are a subset of broad-line Type Ic supernovae. The inferred total rate must then be under $\sim$2,350~Gpc$^{-3}$~yr$^{-1}$ \citep[the upper end of the 740--2600~Gpc$^{-3}$~yr$^{-1}$ range of Perley et al. 2026 (in prep), per][which we take as given for $H_0 = 70$~km~s$^{-1}$~Mpc$^{-1}$ and restate in our cosmology]{2026ApJ..1002..194O}. We set a ceiling of 187.5~Gpc$^{-3}$~yr$^{-1}$ for neutron star mergers, being the sum of the upper ends of the 90\% credible ranges for the binary neutron star and neutron star--black hole rates from GWTC-5 \citep{2026arXiv260527226T}. For the opposite direction, GRB~170817A sets a floor on the faint end of the short GRB luminosity function \citep{2017ApJ...848L..14G,2017ApJ...848L..13A}.


\section{Forward Models} \label{sec:models}
The goal of this paper is to explore a set of GRB types and for each determine the local volumetric rate density, $\rho_0$, above a luminosity limit, the corresponding evolution as a function of redshift, and any additional inference which can arise from viable simulations. The specific method performed is simulating GRB populations over a wide range of assumptions, generating the predicted peak flux distribution at Earth, and comparing with the observed peak flux distribution, $\log N$--$\log P$, above a completeness threshold in Fermi-GBM. The comparison allows for tests of validity, and provides the absolute normalization. The assumed setup of duration classes and corresponding channels is summarized in Table~\ref{tab:classes} and detailed in the following subsections.

For most populations we evaluate the following equation and compare it with the observed $\log N$--$\log P$ distributions:
\begin{equation}
N(>P_{\rm lim}) = \int_0^{z_{\max}} dz \, \frac{\rho_0 \, \epsilon(z)}{1+z} \, \frac{dV_c}{dz}
\int_{L_{\min}}^{L_{\max}} dL \, \phi(L) \, p_{\rm det}(P_{\rm lim} \mid L, z).
\label{eq:master}
\end{equation}
\noindent The first integral handles the rate evolution and volumetric density throughout the universe. $\rho_0$ is the local volumetric rate density in Gpc$^{-3}$~yr$^{-1}$. $\epsilon(z)$ then captures the rate evolution in a dimensionless manner, where $\epsilon(0)=1$. $dV_c/dz$ is the differential comoving volume. We integrate to $z_{\max} = 30$. No star formation history is measured beyond $z \approx 14$, so the rates above that redshift rest on extrapolation. The second integral handles the luminosity function, accounting for correlations between intrinsic spectral properties and brightness. $L$, often referred to as $L_{\rm iso}$, is the isotropic-equivalent peak luminosity in the bolometric (1--10{,}000~keV) rest-frame, matching the 1.024~s peak timescale for long GRBs and 64~ms timescale for short GRBs. $\phi(L)$ is the normalized luminosity function. 

The combination of peak luminosity, spectrum, and distance gives a flux at Earth, allowing determination of the predicted $\log N$--$\log P$ distribution for every set of assumptions. While several papers in the existing literature assume all GRBs in a given class have an identical intrinsic spectrum \citep[e.g.,][]{2010MNRAS.406.1944W,2015MNRAS.448.3026W}, it is known that spectral hardness is positively correlated with peak luminosity, known as the Yonetoku relation \citep{2004ApJ...609..935Y}, which we use here. Thus, we require an integration over the range of intrinsic spectra allowed as a function of luminosity. This is the detection probability,
\begin{equation}
p_{\rm det}(P_{\rm lim} \mid L, z) = \int d\theta_s \, p(\theta_s \mid L) \,
\Theta\left[ L \, \kappa(z; \theta_s) - P_{\rm lim} \right].
\label{eq:selection}
\end{equation}
\noindent Here $\theta_s$ are the spectral parameters of $\alpha$, $\beta$, and $E_{\rm peak}$, being the low-energy index, high-energy index, and peak energy of the Band function for prompt GRB spectra \citep{1993ApJ...413..281B}. $\Theta$ is the Heaviside step function enforcing consideration only of bursts above a fixed flux threshold, $P_{\rm lim}$, enabling comparison to real instruments. When scatter is neglected $p(\theta_s \mid L)$ becomes a delta function, and 
$p_{\rm det}(P_{\rm lim} \mid L, z) = \Theta\left[ L \, \kappa(L, z) - P_{\rm lim} \right]$. 

The conversion of sampled spectrum at a given redshift to flux at Earth is handled by
\begin{equation}
\kappa(z; \theta_s) = \frac{1}{4 \pi d_L^2(z)} \times \frac{1}{k(z; \theta_s)} = \frac{1}{4 \pi d_L^2(z)} \times \frac{\displaystyle\int_{E_{\rm lo}}^{E_{\rm hi}} N(E) \, dE}{\displaystyle\int_{1\,{\rm keV}/(1+z)}^{10^4\,{\rm keV}/(1+z)} E \, N(E) \, dE}.
\label{eq:kappa}
\end{equation}
\noindent $N(E)$ is the photon spectrum, here treated as a Band function, with $E$ in erg in the denominator. The first term converts intrinsic luminosity to flux at Earth assuming isotropic radiation. $d_L$ is the luminosity distance, and is the place where cosmology affects our calculations. The last term is the classic k-correction, converting from a bolometric energy range to the detected range, accounting for cosmological redshift \citep{2001AJ....121.2879B}. For Fermi-GBM $E_{\rm lo}$ is 50 keV and $E_{\rm hi}$ is 300 keV, being the most common energy range for on-board triggers.

\begin{table}
\centering
\caption{Duration classes and the contributing channels. The long GRB $\log N$--$\log P$ distribution is jointly fit to both collapsars and merger origin long GRBs using the observed fraction of each in the nearby universe. $L_{\min}$ is in erg s$^{-1}$. For each channel the first $L_{\min}$ is the limit above which we quote the rate of bright bursts, and the second is the limit of the full distribution. The collapsar low-luminosity segment takes over below $L_{\rm ll}$ (Section~\ref{sec:lf}). Some fits use structured jets instead. There, the low-luminosity collapsars and merger-origin longs are off-axis views of the bright jets, so those two rows are dropped, and the neutron-star merger faint end is also off-axis.}\label{tab:classes}
\begin{tabular}{llll}
\hline
Duration & Channel & $L_{\min}$ & Comment \\
\hline
Long  & Collapsar Jets           & $5 \times 10^{49}$   & Fit with mergers to the GBM long sample \\
      &                          & $5 \times 10^{46}$   & Shape fit; number set by the bright jets \\
      & Merger-Origin Long GRBs  & $5 \times 10^{49}$   & Fit with collapsars to the GBM long sample \\
      &                          & $1 \times 10^{47}$   & Shape taken from the short GRB fit \\
      & Ultra-Long GRBs          & $1 \times 10^{47}$   & Rate fixed from the BAT sample; added to the long model \\
Short & Neutron Star Mergers     & $1 \times 10^{47}$   & Bright and faint bursts fit to the GBM short sample \\
      & Magnetar Giant Flares    & $1 \times 10^{45}$   & Rate fixed from our refit; added to the short model \\
\hline
\end{tabular}
\end{table}

\subsection{Channels} \label{sec:channels}
Long GRBs have contributions from collapsars, mergers, and ultra-long GRBs. We do not model collapsar shock breakout. The fraction of Swift long GRBs within a redshift of 0.3--0.35 which have a merger origin is about 50\%, with a range from 20--70\% \citep{2026arXiv260726133L, 2026arXiv260920787Y} based on the absence of an associated supernova. We do not assume these mergers are binary neutron star or neutron star--black hole mergers. We treat the remainder as collapsars. We model the expected $\log N$--$\log P$ distribution for ultra-long GRBs at a fixed rate and include it in the long GRB model. Then, the merger and collapsar populations are jointly fit with the literature anchor at Swift-BAT sensitivity, considering the full 20--70\% range in our output models.

Short GRBs have contributions from neutron star mergers and magnetar giant flares. We utilize the magnetar giant flare intrinsic modeling from \citet{2026A&A...710A.139T}, which includes a luminosity function, the relationship between spectral hardness and energetics, and the local distribution considering the star formation rates of nearby galaxies. Published literature on magnetar giant flares tends to work on total energetics, rather than fixed luminosity. We take the GBM measurements for two giant flares, GRB~180128A \citep{2024A&A...687A.173T} and 200415A \citep{2021Natur.589..207R,2021Natur.589..211S,2021ApJ...907L..28B}, finding peak-luminosity to total-energy ratios of 6.6 and $\sim$12~s$^{-1}$. We thus scale the $E_{\rm iso}$ distribution to a peak luminosity $L_{\rm iso}$ distribution by multiplying by 10~s$^{-1}$. More importantly, we utilize our determination of the global GBM trigger efficiency instead of the literature value, which considers only the 64~ms trigger timescale. Together we refit the intrinsic local rates, as reported below. This is then used to generate a magnetar giant flare $\log N$--$\log P$ distribution, which is included in the short GRB model at a fixed rate. The rate of neutron star mergers is then fit.

\subsection{Redshift Evolution}
\begin{figure}[htbp]
    \centering
    \includegraphics[width=\textwidth]{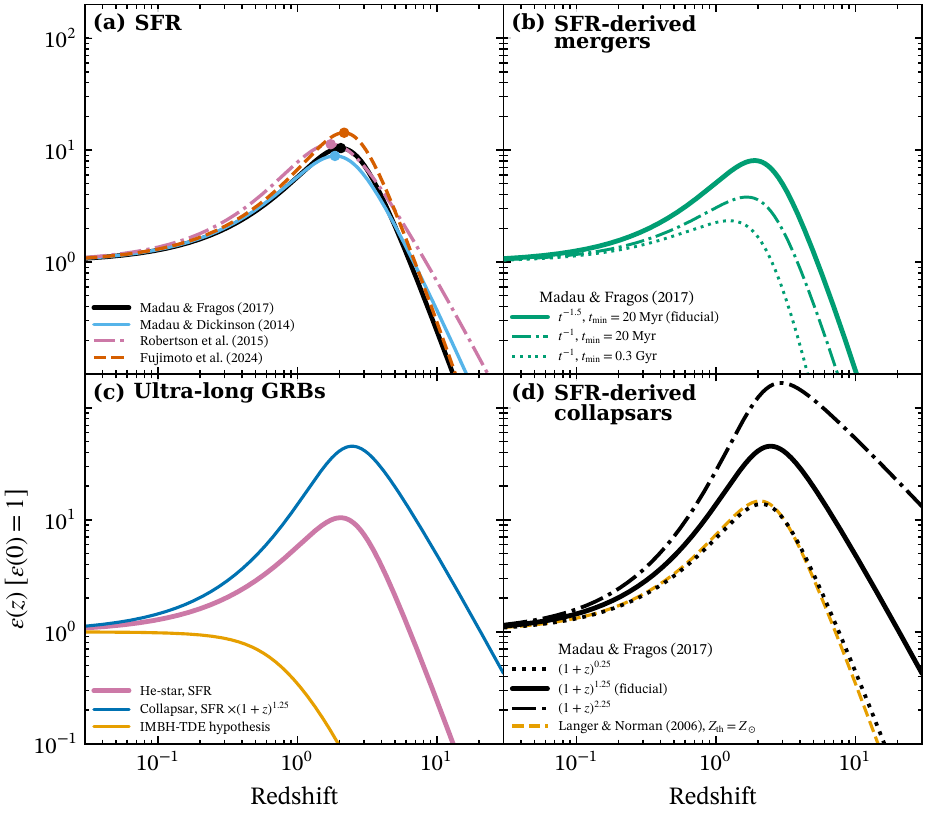}
    \caption{The redshift evolution of our GRB populations, shown as $\epsilon(z)$ with $\epsilon(0)=1$. (a) The four star formation histories. (b) Merger evolution for the \citet{madau2017radiation} history, with the fiducial delay-time distribution and two of the variants. (c) The three options for ultra-long GRBs, being the star formation history alone, collapsar evolution, and a delayed distribution for a tidal disruption origin. (d) Collapsar evolution for the same history at $\delta$ of 0.25, 1.25, and 2.25, being the range with viable models, with a weak metallicity weighting \citep{2006ApJ...638L..63L} for comparison.}
    \label{fig:sfrs}
\end{figure}

We construct a number of relative redshift evolution models, $\epsilon(z)$ for different GRB populations, with an overall summary in Figure~\ref{fig:sfrs}. Most of our models start from one of four star formation rate histories \citep{2014ARA&A..52..415M,robertson2015cosmic,madau2017radiation,fujimoto2024alma}. We neglect errors from individual star formation rate history fits which, when reported, are smaller than the variation between models.

Each progenitor then modifies this curve, as shown in Figure~\ref{fig:sfrs}. In the case of neutron star mergers, a delay is expected because, after star formation, the binary must evolve into the compact objects and then slowly inspiral due to gravitational wave losses. We represent the delay-time distribution as $\propto t^{n}$ above a minimum delay $t_{\min}$, with $n$ from $-3$ to 0 in steps of 0.1 and $t_{\min}$ from 10~Myr to 3.2~Gyr in steps of 0.1~dex. The fiducial values are $n=-1.5$ and $t_{\min}=20$~Myr. The commonly assumed $n=-1$ \citep{1992ApJ...389L..45P,2012ApJ...759...52D} is viable in our short GRB tests for only part of the range of $E_{\rm peak}$--$L$ normalizations we consider, and the host galaxies of short GRBs favor a steeper index \citep{2022ApJ...940L..18Z}.  Merger-origin long GRBs adopt the same functional form and baseline the same fiducial values. They also have variants switching to an index of $-1$, $t^{-1}$ above 0.1~Gyr to approximate neutron star--white dwarf mergers \citep{2018A&A...619A..53T}, and $t^{-1}$ above 0.3~Gyr to approximate black hole--white dwarf mergers \citep{2024MNRAS.535.2800L}. These variants are tested one at a time, with the best-fitting luminosity function, on the \citet{madau2017radiation} star formation history. 

For collapsars the modification function scales as $(1+z)^\delta$ intended to capture the preference of these events for low metallicity, which is more common at early times \citep{2008ApJ...673L.119K,2012ApJ...744...95R,2016ApJ...817....8P,2017ApJ...834..170G}. We span $\delta$ from 0 to 2.5, in steps of 0.25. In both cases these approaches are approximations of physical reality. Delay-time distributions roughly follow a power-law decay, but the prompt mergers have structure. Collapsar evolution is likely some combination of initial mass function evolution for stars, metallicity enrichment, and binary fraction. However, the empirical approach serves our needs. We assume the luminosity function is the same at all redshifts. Evolution of the luminosity with redshift \citep{2012ApJ...749...68S,2016A&A...587A..40P} and a sharp metallicity threshold \citep{2016ApJ...817....8P,2017ApJ...834..170G} are alternatives which we do not vary here, but whose general behavior should be contained in our variations. Broad-line Type Ic supernovae without a detected GRB share the preference of GRB supernovae for low metallicity \citep{2020ApJ...892..153M}, so we assume low-luminosity collapsars evolve as the bright jets.

The origin of ultra-long GRBs is debated. In order to capture the possible $\epsilon(z)$ evolution, our fiducial model tracks star formation rate history, and has both an early evolution version with our $(1+z)^\delta$ collapsar evolution as well as a delayed distribution tracking a possible tidal disruption event evolution, as shown in Figure~\ref{fig:sfrs}. Ultra-long GRBs are about 0.5\% of the long sample, so only the fiducial version is used in the fits. Magnetar giant flares are detected only nearby, where the universe is not homogeneous. Their distance distribution is sampled to nearby galaxies weighted by their star formation rates, as in \citet{2026A&A...710A.139T}.

\subsection{Spectra} \label{sec:spectra}
At fixed $L$ and $z$ the photon flux at Earth in the trigger energy range depends on the intrinsic spectra. Brighter bursts are known to have higher $E_{\rm peak}$, the Yonetoku relation \citep{2004ApJ...609..935Y,2010PASJ...62.1495Y}. We capture this relation and a sampling of the spectral parameters with
\begin{equation}
p(\theta_s \mid L) = p_E(\log_{10}E_{\rm peak} \mid L)\, p_\alpha(\alpha)\, p_\beta(\beta).
\label{eq:factorization}
\end{equation}
\noindent Which when substituted into Equation~\ref{eq:selection} gives
\begin{equation}
p_{\rm det}(P_{\rm lim} \mid L, z) =
\int d\log_{10}E_{\rm peak} \int d\alpha \int d\beta \;
p_E(\log_{10}E_{\rm peak} \mid L)\, p_\alpha(\alpha)\, p_\beta(\beta)\;
\Theta\left[ L\,\kappa(z; E_{\rm peak}, \alpha, \beta) - P_{\rm lim} \right].
\label{eq:selection-full}
\end{equation}

Because we want to sample $E_{\rm peak}$ from a luminosity, we construct an updated calibration sample. $L$ is the rest-frame 1--$10^4$~keV peak luminosity on the same timescale as the flux: 1.024~s for long GRBs and 64~ms for short GRBs. For long GRBs with a spectral measurement and redshift we identify 334 GBM and/or Konus events  with $L \ge 5\times10^{49}$~erg~s$^{-1}$, and $E_{\rm peak}$ known to within 0.3~dex \citep{2021ApJ...913...60P,2017ApJ...850..161T,2021ApJ...908...83T}. We exclude known merger-origin long GRBs, making this our long collapsar representation. Bursts below $5\times10^{49}$~erg~s$^{-1}$ are treated as low-luminosity and subject to variations beyond this relation. The BAT6 sample is left out and used as an independent check. 

For long GRBs we utilize the Band function. For GBM and Konus bursts with multiple reported fits, we accept a Band function when 
\begin{equation}
-2.0 < \alpha < 1.5,
\qquad
\beta < -2.01 \;\; {\rm with} \;\; \sigma_\beta \le 0.5,
\label{eq:goodfit}
\end{equation}
\noindent where $\beta$ must also be off the catalog boundary. If these conditions are not met, we utilize the Comptonized fit parameters and convert them to Band-equivalent with 
\begin{equation}
\log_{10}E_{\rm peak} = \log_{10}E_{\rm peak}^{\rm Comptonized} + \Delta_E,
\qquad
\alpha = \alpha^{\rm Comptonized} + \Delta_\alpha,
\label{eq:band-convention}
\end{equation}
\noindent The values are determined from the Fermi-GBM and Konus-Wind samples where both fits are good, giving $(\Delta_E, \Delta_\alpha) = (-0.078~{\rm dex}, +0.129)$ for Fermi-GBM and $(-0.066~{\rm dex}, +0.12)$ for Konus-Wind. 

Fitting an updated Yonetoku relation gives 
\begin{equation}
p_E(\log_{10}E_{\rm peak} \mid L) = \frac{1}{\sqrt{2\pi}\,\sigma_E}
\exp\left\{ -\frac{\left[\log_{10}E_{\rm peak} - \mu_E(L)\right]^2}{2\,\sigma_E^2} \right\}
\label{eq:pE}
\end{equation}
\noindent with
\begin{equation}
\mu_E(L) = \log_{10}\!\left[348~{\rm keV}\left(\frac{L}{10^{52}~{\rm erg~s^{-1}}}\right)^{0.332\pm0.018}\right],
\qquad
\sigma_E = 0.26~{\rm dex}.
\label{eq:muE}
\end{equation}
\noindent Fitting the three largest subsamples separately gives a normalization between 334 and 345~keV at $10^{52}$~erg~s$^{-1}$, a spread of 0.01~dex.

The spectral indices are drawn from
\begin{equation}
p_\alpha(\alpha) = \mathcal{N}(-0.55,\, 0.35), \qquad p_\beta(\beta) = \mathcal{N}(-2.60,\, 0.29).
\label{eq:palpha-beta}
\end{equation}
\noindent The $\alpha$ distribution is measured from the good Band fits with $\sigma_\alpha \le 0.3$ of \Fermi-GBM long peak spectra above 3~photons~s$^{-1}$~cm$^{-2}$. The $\beta$ distribution is fit to spectra above 20~photons~s$^{-1}$~cm$^{-2}$, 49 measured values and 11 upper limits, and is capped at $-2.05$ in the model so that $E_{\rm peak}$ remains the spectral peak. We treat these parameter draws as independent as none show a correlation that affects the detection threshold.

For short GRBs we instead utilize Comptonized spectra, which dominate the sample of short bursts with measured $E_{\rm peak}$. We apply the standard 2~s duration cut and exclude known magnetar giant flares and collapsars. This is from a sample of 32 short GRBs with a redshift and $E_{\rm peak}$ known to within 0.3~dex, without flux cuts. The spectra are from \Fermi-GBM and Konus-Wind only, and the redshifts are mostly from \citet{2021ApJ...916...89R}, \citet{2022ApJ...940...56F}, and \citet{2022ApJ...940...57N}. The sample includes seven more recent Konus-Wind bursts whose spectra and peak fluxes are reported in GCN circulars \citep{2014GCN.16868....1G,2015GCN.18226....1G,2017GCN.21045....1T,2023GCN.35079....1S,2025GCN.39873....1R,2025GCN.40972....1F,2026GCN.43413....1R}. These report 16~ms peak fluxes, which we convert to 64~ms by dividing by 1.31, the median ratio for the nine short bursts with both measurements \citep{2016ApJS..224...10S,2017ApJ...850..161T}. GRB~170817A is excluded as it is seen off-axis. A direct fit to these bursts gives a normalization of 692~keV, but ignores how they were selected. A flux limit removes hard bursts at a fixed luminosity, and a redshift requires a Swift-BAT detection, which favors soft bursts. With these selections modeled the normalization rises to 1100--1500~keV, depending on the assumed BAT threshold and scatter. With the direct value no model reproduces the observed $E_{\rm peak}$ of the far larger short sample of Section~\ref{sec:subsamples}. We therefore fit the normalization jointly to the two samples, being the redshift bursts with their selections and the larger sample under the short GRB models which pass our other tests. The redshift bursts prefer lower values and the larger sample higher values. The joint fit gives 1380--1490~keV depending on the assumed BAT threshold, with an uncertainty of about 0.07~dex. We adopt 1445~keV, near the middle of these values, and vary it from 1180 to 1700~keV in Section~\ref{sec:short-results} to cover this uncertainty. The slope is consistent with the long collapsar value, so we fix it to that value. The result is
\begin{equation}
\mu_E^{\rm short}(L) = \log_{10}\!\left[1445~{\rm keV}\left(\frac{L}{10^{52}~{\rm erg~s^{-1}}}\right)^{0.332}\right],
\qquad \sigma_E^{\rm short} = 0.30~{\rm dex},
\label{eq:muE-short}
\end{equation}
\noindent with $p_\alpha^{\rm short} = \mathcal{N}(-0.45,\, 0.35)$. 
Neutron-star mergers below the short-GRB calibration range, from $10^{47}$ to about $10^{50}$~erg~s$^{-1}$, take Equation~\ref{eq:muE-short} extrapolated. GRB~170817A, at $1.6\times10^{47}$~erg~s$^{-1}$ \citep{2017ApJ...848L..14G,2017ApJ...848L..13A}, peaks about 0.7~dex above that extrapolation.

Merger-origin long GRBs are detected on the 1.024~s timescale and fit jointly with collapsars. Six bursts have redshift and measured $E_{\rm peak}$ \citep{2006Natur.444.1044G,2022ApJ...931L..23L,2022Natur.612..223R,2024Natur.626..737L,2026arXiv260920787Y}. Our fiducial model adopts a Comptonized spectrum as this is the most common best fit model. This gives 
\begin{equation}
\mu_E^{\rm merger}(L) = \log_{10}\!\left[1648~{\rm keV}\left(\frac{L}{10^{52}~{\rm erg~s^{-1}}}\right)^{0.332}\right],
\qquad \sigma_E^{\rm merger} = 0.30~{\rm dex},
\label{eq:muE-merger}
\end{equation}
\noindent and $p_\alpha^{\rm merger} = \mathcal{N}(-0.95,\, 0.24)$. The sample is too small to constrain the slope or the scatter, so we fix the slope to the collapsar value and the scatter to the short GRB value. The same kernel applies over the full merger-origin luminosity range, down to $10^{47}$~erg~s$^{-1}$.

Low-luminosity collapsars, below $L_{\rm ll}$, need not follow the bright relation: GRB~980425 has a rest-frame peak energy of about 120~keV, where the relation gives under 10~keV at its luminosity \citep{2007ApJ...654..385K}. Below $L_{\rm ll}$ we therefore draw $\log_{10}E_{\rm peak}$ uniformly between the extrapolated relation and its value at the break, convolved with the long-GRB scatter,
\begin{equation}
p_E^{\rm ll}(\log_{10}E_{\rm peak} \mid L) = \frac{1}{\mu_E(L_{\rm ll}) - \mu_E(L)} \int_{\mu_E(L)}^{\mu_E(L_{\rm ll})} dm\;
\mathcal{N}\!\left(\log_{10}E_{\rm peak};\, m,\, \sigma_E\right), \qquad L < L_{\rm ll},
\label{eq:pE-ll}
\end{equation}
\noindent with $\alpha$ and $\beta$ from Equation~\ref{eq:palpha-beta}. The upper edge is 60, 88, 129, and 188~keV for $L_{\rm ll} = 5\times10^{49}$, $1.6\times10^{50}$, $5\times10^{50}$, and $1.6\times10^{51}$~erg~s$^{-1}$. At $10^{47}$~erg~s$^{-1}$ the range runs from 8~keV to that edge, covering both soft events on the relation and hard events like GRB~980425. At and above $L_{\rm ll}$ the kernel is Equation~\ref{eq:pE}.

Magnetar giant flares follow \citet{2026A&A...710A.139T}. Fitting $\log_{10}E_{\rm peak}$ against $\log_{10}L$ for the eleven flares of their sample, with $L = 10~{\rm s}^{-1}\,E_{\rm iso}$, gives
\begin{equation}
\log_{10}E_{\rm peak}^{\rm MGF}(L) = \log_{10}\!\left[916~{\rm keV}\left(\frac{L}{10^{47}~{\rm erg~s^{-1}}}\right)^{0.273}\right],
\label{eq:ep-mgf}
\end{equation}
\noindent with an rms of 0.16~dex. $\alpha$ rises linearly in $\log_{10}E_{\rm peak}$ from $-1$ at 300~keV to 0 at 1~MeV and is constant outside that range, and $\beta = -3.7$ reproduces the exponential cutoff of their Comptonized fits. Bright flares, which dominate extragalactic detections, peak above 1~MeV, so they lose 50--300~keV photons compared with a fixed GRB~200415A-like spectrum. Ultra-long GRBs take a single long-GRB Band spectrum on the 1.024~s timescale, with $\alpha = -1.0$, $\beta = -2.25$, and a rest-frame $E_{\rm peak}$ of 511~keV. 

Equation~\ref{eq:selection-full} has no closed form, so we evaluate it numerically. We sample the scatter in $E_{\rm peak}$ at seven values and each spectral index at three values, with Gauss--Hermite weights. This gives 63 spectra at each luminosity for long GRBs and 21 for short GRBs, which have no $\beta$. For a given flux limit and redshift, each spectrum corresponds to a minimum luminosity which can be detected. Carrying every one of these through the full set of models is expensive, so we compress them into 20 weighted thresholds,
\begin{equation}
p_{\rm det}(P_{\rm lim} \mid L, z) \simeq \sum_{k=1}^{20} w_k\,
\Theta\!\left[ L - L_k(P_{\rm lim}, z) \right],
\qquad \sum_k w_k = 1,
\label{eq:selection-quad}
\end{equation}
\noindent where $w_k$ and $L_k$ are the weights and threshold luminosities of the compressed set. The rate above a flux limit is then the weighted sum of the fraction of the luminosity function above each threshold. We confirmed that 20 thresholds reproduce the full calculation to within 0.03\% in every quantity we compare with data.

We perform several checks that this spectral description is reasonable. First, for each burst in the calibration samples we calculate where its measured $E_{\rm peak}$ falls within the distribution predicted for its luminosity. If the description is correct these positions are uniformly distributed, which holds for each long GRB sample. The short calibration bursts remain in mild tension with the adopted relation once their selection is modeled. The same test on $\alpha$ shows an offset for the Konus-Wind bursts, as Konus-Wind reports indices which are softer than \Fermi-GBM by 0.24 on average; our $\alpha$ distribution is defined on the \Fermi-GBM scale. Second, most bursts have no redshift, but they do have a measured $E_{\rm peak}$. A viable model must reproduce the observed $E_{\rm peak}$ distributions of the \Fermi-GBM long, BAT-selected, and \Fermi-GBM short samples, and the luminosities of the BAT6 sample, which depend on both the spectra and the population. These tests are described in Section~\ref{sec:gates}. Lastly, for short GRBs the choice of a Comptonized spectrum over a Band function lowers the luminosity needed for detection by about 0.1~dex at low redshift and less at higher redshift.

\subsection{Luminosity Functions} \label{sec:lf}
We utilize broken power-law luminosity functions, shallower below a break $L_*$ and steeper above it,
\begin{equation}
\phi(L) = A
\left\{
\begin{array}{ll}
(L / L_*)^{s_{\rm low}} & L_{\min} \le L < L_* \\[4pt]
(L / L_*)^{s_{\rm high}} & L_* \le L \le L_{\max}
\end{array}
\right.
\label{eq:lf}
\end{equation}
\noindent At this stage we are only interested in the relative distribution, so $A$ is set so $\phi(L)$ integrated over $L_{\min}$ to $L_{\max}$ equals unity. Each luminosity function of this type is then determined by a set of $s_{\rm low}$, $s_{\rm high}$, and $L_*$. Given the eight orders of magnitude spanned by our luminosity functions, we work in log space, noting $dN/d\log L \propto L^{s+1}$. We use a single $L_{\max}$ of $5\times10^{54}$~erg~s$^{-1}$ for collapsars and mergers, being just above the most luminous bursts observed. The allowed values for each channel are given in Table~\ref{tab:luminosity}.

To include low-luminosity collapsars, we further extend the luminosity function with an additional break $L_{\rm ll}$, joined continuously, as
\begin{equation}
\phi(L) = A
\left\{
\begin{array}{ll}
(L / L_{\rm ll})^{s_{\rm ll}} & L_{\min} \le L < L_{\rm ll} \\[4pt]
(L / L_{\rm ll})^{s_{\rm low}} & L_{\rm ll} \le L < L_* \\[4pt]
(L_* / L_{\rm ll})^{s_{\rm low}}\, (L / L_*)^{s_{\rm high}} & L_* \le L \le L_{\max}.
\end{array}
\right.
\label{eq:lf-collapsar}
\end{equation}
\noindent We do not know where the low-luminosity population takes over, so $L_{\rm ll}$ takes one of four values, $5\times10^{49}$, $1.6\times10^{50}$, $5\times10^{50}$, or $1.6\times10^{51}$~erg~s$^{-1}$. As the two segments are joined continuously, the number of low-luminosity collapsars is not a free parameter. It is set by the bright jets and the slope $s_{\rm ll}$. 

Short GRBs from neutron star mergers use Equation~\ref{eq:lf} over the full range, from $10^{47}$~erg~s$^{-1}$ to $L_{\max}$. The faint end is then an extrapolation of the slope measured from brighter bursts, tested against GRB~170817A and the gravitational-wave rate.

There are too few merger-origin long GRBs to fit a luminosity function of their own. Instead we assume they share the shape of the short GRB luminosity function; however, their rate, delay times, and spectra remain separate. The short GRB fit is performed first. From the models which pass the short GRB tests and the faint share of nearby merger-origin long GRBs (Section~\ref{sec:gates}), at the fiducial delay-time distribution, we take three shapes, being the best fit and the models with the lowest and highest $s_{\rm low}$. These have $s_{\rm low}$ of $-1.3$, $-1.5$, and $-1.1$. We use these two extremes because merger-origin long GRBs mostly affect the tests at low luminosity, which are controlled by the low-end slope. Each shape is used unchanged from $10^{47}$~erg~s$^{-1}$ to $L_{\max}$.

Two channels have luminosity functions which are set outside the fit. Ultra-long GRBs use Equation~\ref{eq:lf} with the long GRB slopes of \citet{2014MNRAS.444...15H}, $-0.95$ and $-2.59$, and a break of $3.6\times10^{50}$~erg~s$^{-1}$, about 20 times below the break found there, from $10^{47}$ to $10^{54}$~erg~s$^{-1}$. Their rate is set by the ten bursts of the BAT sample and checked against the Konus-Wind count. Magnetar giant flares follow a single power law, $\phi(L) \propto L^{-1.76}$, from $10^{45}$ to $5.75\times10^{48}$~erg~s$^{-1}$ \citep{2026A&A...710A.139T}.

\begin{table}
\centering
\caption{Luminosity-function parameters without structured jets. Each heading gives the channel and its luminosity range in erg~s$^{-1}$. We require $s_{\rm high} \le s_{\rm low} - 0.3$ and $L_* > L_{\rm ll}$.}\label{tab:luminosity}
\begin{tabular}{lll}
\hline
Parameter & Range & Step \\
\hline
\multicolumn{3}{l}{Collapsar jets, $L_{\rm ll}$ to $5\times10^{54}$} \\
\quad $s_{\rm low}$ & $-3.0$ to $+0.9$ & 0.1 \\
\quad $s_{\rm high}$ & $-5.9$ to $-1.2$ & 0.1 \\
\quad $L_*$ & $10^{50}$ to $5\times10^{54}$ & 0.05 dex \\
\multicolumn{3}{l}{Low-luminosity collapsars, $5\times10^{46}$ to $L_{\rm ll}$} \\
\quad $s_{\rm ll}$ & $-3.0$ to $-1.0$ & 0.2 \\
\quad $L_{\rm ll}$ & $5\times10^{49}$ to $1.6\times10^{51}$ & 0.5 dex \\
\multicolumn{3}{l}{Neutron-star mergers, $10^{47}$ to $5\times10^{54}$} \\
\multicolumn{3}{l}{\quad $s_{\rm low}$, $s_{\rm high}$, and $L_*$ as for collapsar jets} \\
\multicolumn{3}{l}{Merger-origin long GRBs, $10^{47}$ to $5\times10^{54}$} \\
\multicolumn{3}{l}{\quad Three shapes from the short GRB fit} \\
\hline
\end{tabular}
\end{table}

\subsection{Structured Jets} \label{sec:structure}
The low-luminosity channels above treat faint bursts as intrinsically faint. The alternative is that they are ordinary bright jets viewed off-axis \citep{2002MNRAS.332..945R,2002ApJ...571..876Z,2004ApJ...601L.119Z,2015MNRAS.450.3549S,2019MNRAS.485.1435H}, as is known to be the case for GRB~170817A \citep{2019MNRAS.489.1919T,2019Sci...363..968G}. To test this we construct a set of models where each channel has a single population of jets and the faint end of the luminosity function arises purely from jet structure. 

A jet with on-axis luminosity $L_c$ is observed with isotropic-equivalent luminosity $L = x(\theta_v)\,L_c$, where $x$ captures how the emission falls off with angle and $\theta_v$ is the viewing angle. We utilize three profiles:
\begin{equation}
x(\theta_v) =
\left\{
\begin{array}{ll}
\exp\left(-\theta_v^2 / 2\theta_c^2\right) & \mbox{Gaussian} \\[4pt]
\min\left[1,\, (\theta_v/\theta_c)^{-k}\right] & \mbox{power-law wing} \\[4pt]
1 \;\; (\theta_v \le \theta_j), \quad 0 \;\; (\theta_v > \theta_j) & \mbox{top-hat.}
\end{array}
\right.
\label{eq:jet-profiles}
\end{equation}
\noindent Here $\theta_c$ is the angular size of the jet core and $\theta_j$ is the half-opening angle of a top-hat jet. We call the luminosity function of the on-axis luminosities $\phi_c$. It is the broken power law of Equation~\ref{eq:lf} from $5\times10^{49}$~erg~s$^{-1}$ to $L_{\max}$. The luminosity function observed at Earth is then 
\begin{equation}
\phi(L) = \int K(x)\, \phi_c(L/x)\, \frac{dx}{x},
\label{eq:apparent-lf}
\end{equation}
\noindent where $K(x)$ is the distribution of $x$ for random orientations.

We count a burst as prompt emission when $L$ exceeds the minimum for its channel, being $5\times10^{46}$~erg~s$^{-1}$ for collapsars and $10^{47}$~erg~s$^{-1}$ for mergers. The fraction of jets seen above this minimum, over all on-axis luminosities and viewing angles, is the detected fraction above $L_{\min}$, $f_{\rm det}$. Then, the intrinsic rate of jets (including those oriented away from Earth) is
\begin{equation}
\rho_{\rm jet} = \rho_0 / f_{\rm det}.
\label{eq:rho-jet}
\end{equation}
\noindent This is the value which should be compared against progenitor rates. For top-hat jets this is $f_{\rm det} = 1-\cos\theta_j$. A jet with a faint wing is seen further from its axis when the minimum is lower, so $f_{\rm det}$ depends on $L_{\min}$ as well as on the jet structure. Merger-origin GRBs of both short and long type are assumed to share the same jet structure.

The jet structures we explore are listed in Table~\ref{tab:structure}. For the distributions of opening angles we use log-normal fits to the measured angles, and Gaussian jets with $\theta_c = \theta_j/\sqrt{2}$, sampled across each distribution. The measured angles of \citet{2023ApJ...959...13R} are likely the narrowest jets, as wide jets break late and give only lower limits. Our own fit to their measurements and 19 lower limits gives a median of about $12^{\circ}$, which lies between our two merger distributions.

\begin{table}
\centering
\caption{Jet structures explored. Short GRBs and merger-origin long GRBs share the merger column.}\label{tab:structure}
\begin{tabular}{lll}
\hline
Structure & Collapsars & Mergers \\
\hline
Gaussian, $\theta_c$ & $1.5^\circ$, $2.1^\circ$, $3^\circ$, $5.5^\circ$, $10^\circ$ & $1^\circ$, $2.1^\circ$, $3.4^\circ$, $8^\circ$, $18^\circ$ \\
Power-law wing, $\theta_c$ & as Gaussian & as Gaussian \\
\quad with $k$ of 3, 4, 5, 6, 8 & & \\
Top-hat & any $\theta_j$ & any $\theta_j$ \\
Distribution of $\theta_j$ & \citet{2016ApJ...818...18G} & \citet{2015ApJ...815..102F}; \\
 & & \citet{2023ApJ...959...13R} \\
Lorentz factor varying with angle, four cases & $\Gamma_c = 300$ & $\Gamma_c = 250$ \\
Jet with a cocoon & $30^\circ$, $\Gamma = 3$ & $30^\circ$, $\Gamma = 3$ \\
\hline
\end{tabular}
\end{table}

The profiles above only describe how the luminosity falls with angle. Physically, both the energy and the Lorentz factor of a jet vary with angle, and the observed emission is the sum over the Doppler-boosted surface of the jet \citep{2015MNRAS.450.3549S}. We therefore also consider four cases built in this manner, with an on-axis Lorentz factor $\Gamma_c$ of 300 for collapsars \citep{2013MNRAS.428.1410G} and 250 for mergers \citep{2019Sci...363..968G}. In the first the energy is Gaussian and the Lorentz factor is the same at all angles. In the second $\Gamma - 1$ falls with angle as the energy does, and material with $\Gamma < 50$ is taken to give no prompt emission, following the limit inferred for long GRBs by \citet{2019MNRAS.482.5430B}. Compactness alone allows a lower value, about 5 for GRB~170817A \citep{2019MNRAS.483.1247M}, which would let these jets be seen further off axis. The third is the same assumption, but without the enforced limit. The fourth replaces the Gaussian with a $k = 4$ power-law wing. Lastly, we add a cocoon to the second case, being a uniform component out to $30^\circ$ with $\Gamma = 3$ and $10^{-5}$ of the core energy per solid angle. 

When we vary the collapsar jet we hold the merger jet fixed. We use the power-law wing with $k = 4$ and $\theta_c = 3.4^\circ$ as it passes every short GRB test. For the cases where the Lorentz factor varies with angle, collapsars and mergers use the same case. All of these models use the \citet{madau2017radiation} star formation history, with $\delta$ of 0.75, 1.25, and 2.0 for collapsars.

An additional choice is the spectrum of an off-axis burst. By default we assign the spectrum which the $E_{\rm peak}$--$L$ relation gives for its observed luminosity. We bracket this with two variants, applied to collapsar jets with the Gaussian, $k = 4$, and $k = 6$ profiles, at $\theta_c$ of $1.5^\circ$, $3^\circ$, and $10^\circ$ and $\delta = 1.25$. In the soft variant the peak energy falls as $\theta_v^{-2}$ outside the core, as inferred for short GRBs by \citet{2023A&A...680A..45S}. The hard variant, motivated by GRB~980425, gives an off-axis burst the peak energy of its on-axis jet. We do not apply this to merger jets as we do not test spectrum and luminosity together for these bursts.

Lastly, the nearby collapsar sample of Section~\ref{sec:subsamples} leaves out GRB~100316D as it is unclear if there was a jet. It may be possible for the extremely long, soft bursts to be off-axis jets, so we give the structured-jet results both without it and with it added to the nearby collapsars below $10^{48}$~erg~s$^{-1}$. GRB~060218 is not considered as it is below the flux limit of the nearby sample.

\subsection{Cosmology} \label{sec:cosmology}
Our rates depend on the assumed cosmology through the luminosity distance and the comoving volume. Our default is the flat cosmology of \citet{2020A&A...641A...6P}, with $H_0 = 67.66$~km~s$^{-1}$~Mpc$^{-1}$ and $\Omega_m = 0.310$. We consider three alternatives, quoting $H_0$ in the same units. The first is a round concordance cosmology with $H_0 = 70$ and $\Omega_m = 0.30$, which is sometimes used in GRB literature. The second is the default with $H_0 = 73$, matching high values claimed from local distance ladder approaches \citep{2022ApJ...934L...7R}. The third is the evolving dark energy fit of \citet{2025PhRvD.112h3515A}, with $H_0 = 66.72$, $\Omega_m = 0.319$, $w_0 = -0.756$, and $w_a = -0.83$.

Most of the effect is a simple rescaling. At a fixed redshift, raising $H_0$ by a factor $r$ lowers every distance by $r$ and every volume by $r^3$. The observed fluxes, redshifts, and burst counts are unchanged. Thus, the luminosity inferred for each burst falls by $r^2$ and the inferred rate rises by $r^3$. For $H_0 = 73$ the rates rise by 26\%, and for the concordance cosmology by 11\%. For the evolving dark energy fit they fall by 4\%, though here the shape of the expansion history also differs. Once the $H_0$ factor is removed, its volume per unit redshift is 4--8\% below the default. This rescaling cannot be done for things with physical units, which includes the external gravitational-wave merger rate, luminosity thresholds (minimum, and break values), and merger delay times. We restate the luminosities of the $E_{\rm peak}$--$L$ relations of Section~\ref{sec:spectra}, which are calibrated in the default cosmology.

To test this we repeat the full calculation in each alternative cosmology for a subset of the models, being two star formation histories \citep{2014ARA&A..52..415M,madau2017radiation}, each with $\delta$ of 1.25 and 2.0, together with the short GRB models. For the two cases which change $H_0$ the rates move by close to the expected factors. For $H_0 = 73$ the lower end of the bright collapsar rate rises by a factor of 1.24, against the expected 1.26. For the evolving dark energy fit it rises by 2\%. The upper end of the total collapsar rate is more sensitive, rising from 208 to 460~Gpc$^{-3}$~yr$^{-1}$ for $H_0 = 73$. This comes from more models passing the faint share test, and not from the change in volume. The number of viable long GRB models grows by about a quarter for $H_0 = 73$ and falls by up to 12\% for the other two. The number of viable short GRB models changes by under 1\%, and the rate of bright short GRBs rises by 15--18\% for $H_0 = 73$. We therefore report results in the default cosmology.

\section{Tests} \label{sec:gates}
We run a large suite of models spanning the variations mentioned in Section~\ref{sec:models} and preserve those capable of matching the observed $\log N$--$\log P$ distributions. We then compare these models against observed redshift, luminosity, and spectral samples as well as rates measured from other surveys. Our main motivation is understanding the full range of viable intrinsic rates for various GRB samples, which are those that are within the 95\% confidence interval of all tests. For a test on a distribution this requires a $p$-value of at least 0.05. For a test on a count we utilize the one-sided 95\% Garwood limit on the observed number, being a lower limit when the sample is incomplete and an upper limit when the model must stay under the observed number. Rates from other surveys are used at their published limits. The tests are summarized in Table~\ref{tab:tests} and detailed below.

\begin{table}
\centering
\caption{Tests applied to each model at 95\% confidence. Luminosities are in erg~s$^{-1}$, rates in Gpc$^{-3}$~yr$^{-1}$, and fluxes in photons~s$^{-1}$~cm$^{-2}$.}\label{tab:tests}
\begin{tabular}{llll}
\hline
Test & Data & Statistic & Requirement \\
\hline
\multicolumn{4}{l}{Long and short GRBs} \\
\quad Flux distribution & GBM long sample above 0.7 & Deviance, simulated & $p \ge 0.05$ \\
 & GBM short sample above 3.5 & Deviance, simulated & $p \ge 0.05$ \\
\quad Observed $E_{\rm peak}$ & 846 GBM long bursts above 3 & Kolmogorov--Smirnov & $p \ge 0.05$ \\
 & 135 above the BAT6 threshold & Kolmogorov--Smirnov & $p \ge 0.05$ \\
 & 204 GBM short bursts above 5 & Kolmogorov--Smirnov & $p \ge 0.05$ \\
\multicolumn{4}{l}{Long GRBs} \\
\quad High redshift count & 18 BAT bursts at $z \ge 5$ & Garwood lower limit & expected $\ge 11.6$ \\
\quad BAT6 redshifts & 56 redshifts & Cram\'er--von Mises & $p \ge 0.05$ \\
\quad Nearby collapsars & 5 with $L \ge 5\times10^{49}$ & Garwood lower limit & expected $\ge 2.0$ \\
 & 2 with $10^{48} \le L < 5\times10^{49}$ & Garwood lower limit & expected $\ge 0.36$ \\
 & 1 with $L < 10^{48}$ & Garwood lower limit & expected $\ge 0.05$ \\
\quad Faint share, collapsars & 3 of 8 below $5\times10^{49}$ & Binomial, two-sided & $p \ge 0.05$ \\
\quad Faint share, mergers & 3 of 12 below $5\times10^{49}$ & Binomial, two-sided & $p \ge 0.05$ \\
\quad Supernova rate & Broad-line Type Ic rate & Ceiling & $\rho_0(L > 5\times10^{46}) \le 2350$ \\
\quad BAT6 luminosities & 55 peak luminosities & Cram\'er--von Mises & $p \ge 0.05$ \\
\quad Faint BAT6 bursts & 0 of 58 below $5\times10^{49}$ & Garwood upper limit & expected $\le 3.0$ \\
\multicolumn{4}{l}{Short GRBs} \\
\quad Merger rate & GWTC-5 & Ceiling & $\rho_0(L > 10^{47}) \le 187.5$ \\
\quad Collimated merger rate & GWTC-5 and a $26^\circ$ jet & Ceiling & $\rho_0(L > 5\times10^{49}) \le 19$ \\
\quad GRB~170817A & 1 burst in the GBM mission & Poisson & chance $\ge 1\%$ \\
\hline
\end{tabular}
\end{table}

\subsection{Flux Distribution}
We compare both long and short GRB samples to the \Fermi-GBM flux samples above their completeness thresholds, in logarithmic bins of peak flux to determine whether a model can explain the observed shapes. For long GRBs the model is the sum of collapsars, merger-origin long GRBs, and the fixed ultra-long component. For short GRBs the model is neutron star mergers plus the fixed magnetar giant flare component. We scale the model to the observed total and compute the deviance,
\begin{equation}
D = 2 \sum_i n_i \ln\left(n_i / m_i\right),
\label{eq:deviance}
\end{equation}
\noindent where $n_i$ and $m_i$ are the observed and model counts in bin $i$. The $p$-value is determined by simulation. For each pair of slopes we find the $L_*$ with the lowest deviance, draw at least 2000 samples from that model, and refit $L_*$ to each. The $p$-value of a given $L_*$ is then the fraction of simulated samples whose lowest deviance is at or above the deviance of that $L_*$ against the real data. Thus, the passing values of $L_*$ form a band around the best fit.

\subsection{Observed Peak Energies}
This test is also applied to both classes. We compare the observed $E_{\rm peak}$ of the three samples in Section~\ref{sec:subsamples} with the model distribution for bursts detected above the same thresholds, utilizing the one-sample Kolmogorov--Smirnov statistic. The second long sample tests our model of the BAT selection without requiring redshifts. The short GRB model includes the magnetar giant flares. Each burst is weighted by its class probability.

This comparison is sensitive to the absolute $E_{\rm peak}$ scale of the model. The fitted normalization of the $E_{\rm peak}$--$L$ relation is uncertain by 0.02~dex, and it changes by a similar amount between the GBM bursts alone and the combined GBM and Konus-Wind calibration sample. We therefore allow a shift of up to 0.05~dex, shared by the two long samples and separate for the short sample, and take the best $p$-value. The short normalization is less certain, which we treat by varying it in Section~\ref{sec:short-results}.

\subsection{Long GRB Tests}
The following tests apply only to long GRBs, and are run at each nearby merger fraction and for each of the three merger-origin long shapes.
\begin{itemize}
    \item \textbf{High redshift count.} High-redshift bursts constrain how strongly the collapsar rate rises towards early times. The data are the BAT long GRBs at $z \ge 5$ with a peak flux of at least 0.6~photons~s$^{-1}$~cm$^{-2}$ in 15--150~keV. The model value is the number of such collapsars BAT detects in 20.3~yr. Follow-up is incomplete, so the observed number is a lower limit.
    \item \textbf{BAT6 redshifts.} The model is the redshift distribution of long GRBs above the BAT6 flux threshold. We utilize the one-sample Cram\'er--von Mises statistic,
    \begin{equation}
    W^2 = \frac{1}{12n} + \sum_{i=1}^{n} \left[ F(x_i) - \frac{2i-1}{2n} \right]^2,
    \label{eq:cvm}
    \end{equation}
    where $x_i$ are the $n$ observed values in increasing order and $F$ is the cumulative distribution of the model. We use this statistic as it weighs the whole distribution, where the Kolmogorov--Smirnov statistic uses only the largest difference.
    \item \textbf{Nearby collapsars.} The low-luminosity end of the collapsar distribution is only observed nearby. The data are the collapsars at $z \le 0.35$ of Section~\ref{sec:subsamples}, in three ranges of luminosity. The model value is the number of collapsars BAT detects in each range over the exposure of that sample. Follow-up is incomplete, so the observed number is a lower limit.
    \item \textbf{Faint share of nearby collapsars.} The counts above only limit the number of faint bursts from below. To limit them from above we utilize the share of these collapsars which are below $5\times10^{49}$~erg~s$^{-1}$, compared with the same share among the collapsars the model predicts BAT to detect at $z \le 0.35$. 
    \item \textbf{Faint share of nearby merger-origin long GRBs.} When including those without spectral measurements, up to 3 of the 12 nearby merger-origin long GRBs are faint. The predicted share depends on the shape of the luminosity function.
    \item \textbf{Supernova rate.} Collapsars are a subset of broad-line Type Ic supernovae, so their total rate must be under the rate of these supernovae.
    \item \textbf{BAT6 luminosities.} We compare the model of the long GRB luminosity distribution above the BAT6 threshold to the sample, utilizing the one-sample Cram\'er--von Mises statistic. BAT6 bursts are spectrally harder than the model at fixed BAT flux, which raises their luminosities. We therefore allow a downward shift of the observed luminosities of up to 0.07~dex.
    \item \textbf{Faint BAT6 bursts.} None of the BAT6 bursts with a measured luminosity is below $5\times10^{49}$~erg~s$^{-1}$. The model value is the number of the 58 BAT6 bursts expected below this luminosity, providing an upper limit.
\end{itemize}

\subsection{Short GRB Tests}
Short GRBs lack a sample with complete redshifts and thus limit the viable tests to those that bound the luminosity function. 
\begin{itemize}
    \item \textbf{Merger rate.} The rate of short GRBs from neutron star mergers (above $10^{47}$~erg~s$^{-1}$) must be under the sum of the intrinsic rate of binary neutron star and neutron star-black hole mergers as measured by the gravitational wave networks \citep{2026arXiv260527226T}. For structured jets this limit is applied to the rate of jets, Equation~\ref{eq:rho-jet}.
    \item \textbf{Collimated merger rate.} Without jet structure, bright bursts arise from those viewed within the jet. The rate of these events must then be lower than the rate of mergers. The smallest collimation-corrected factor we consider is 9.9, arising from the widest opening angle considered of $26^\circ$, the upper end of the $16 \pm 10^\circ$ of \citet{2015ApJ...815..102F}. Then, the rate above $5\times10^{49}$~erg~s$^{-1}$ multiplied by 9.9 must be under the gravitational-wave merger rate.
    \item \textbf{GRB~170817A.} A viable model must also be able to produce GRB~170817A. We require a floor of expecting at least 1 GBM detection at least 1\% of the time from bursts between $10^{47}$ and $5\times10^{47}$~erg~s$^{-1}$ over the full mission.
\end{itemize}


\section{Results} \label{sec:results}
The local rates of each population are summarized in Table~\ref{tab:rates}. Our goal is the full range of viable rates, so each range is the span of the models which pass every test of Section~\ref{sec:gates}. The choice of star formation history changes the ends of each range by at most $\sim$30\%, which is far less than the width of the ranges, so we do not separate the results by star formation history. 

For collapsars, merger-origin long GRBs, and short GRBs from neutron star mergers, on-axis rates are given for the total, bright, and faint samples. We also give the sum of the merger-origin long GRBs and the neutron star merger short GRBs, being the total rate of GRBs from mergers. The gravitational-wave limit is applied only to the short GRBs, as the progenitors of merger-origin long GRBs are not certain.

For the bright samples we also provide collimation-corrected rates, based on jet opening angles published in the literature and detailed below. Faint bursts are left uncorrected, as it is unknown whether they are collimated. We also give the total rates of jets in our structured jet models.

Lastly, we give the best rates where the flux distribution determines them, being the range of the best-fitting viable models over every viable star formation history and $\delta$. For the total and faint collapsar rates the best fits scatter across most of the viable range, so none is given.

\begin{table}
\centering
\caption{Local rates of each population in Gpc$^{-3}$~yr$^{-1}$. On-axis rates are for bursts pointed at Earth, and corrected rates include jets oriented away from Earth. $L$ is the isotropic-equivalent peak luminosity over 1--$10,000$~keV, on the 1.024~s timescale for collapsars, merger-origin long GRBs, and ultra-long GRBs, and on the 64~ms timescale for short GRBs and magnetar giant flares.}\label{tab:rates}
\begin{tabular}{lllll}
\hline
Population & Rate & $L$ (erg~s$^{-1}$) & Viable range & Best \\
\hline
\multicolumn{5}{l}{Collapsars} \\
\quad All & On-axis & $> 5\times10^{46}$ & 1.9--290 & \\
\quad Bright & On-axis & $> 5\times10^{49}$ & 0.045--0.56 & 0.053--0.14 \\
\quad Faint & On-axis & $5\times10^{46}$--$5\times10^{49}$ & 1.8--290 & \\
\quad Bright & Corrected & $> 5\times10^{49}$ & 2.2--27 & 2.6--6.9 \\
\quad Structured jets & Corrected & $> 5\times10^{49}$ on-axis & 1.3--380 & \\
\multicolumn{5}{l}{Merger-origin long GRBs} \\
\quad All & On-axis & $> 10^{47}$ & 0.091--15 & 0.43--3.2 \\
\quad Bright & On-axis & $> 5\times10^{49}$ & 0.017--0.89 & 0.058--0.43 \\
\quad Faint & On-axis & $10^{47}$--$5\times10^{49}$ & 0.068--14 & 0.37--2.7 \\
\quad Bright & Corrected & $> 5\times10^{49}$ & $>$0.17--8.8 & $>$0.57--4.2 \\
\quad Structured jets & Corrected & $> 5\times10^{49}$ on-axis & 1.3--16 & \\
\multicolumn{5}{l}{Neutron star merger short GRBs} \\
\quad All & On-axis & $> 10^{47}$ & 3.7--190 & 4.4--7.1 \\
\quad Bright & On-axis & $> 5\times10^{49}$ & 0.34--4.5 & 0.51--0.96 \\
\quad Faint & On-axis & $10^{47}$--$5\times10^{49}$ & 3.2--190 & 3.8--6.1 \\
\quad Bright & Corrected & $> 5\times10^{49}$ & $>$3.4--44 & $>$5.0--9.5 \\
\quad Structured jets & Corrected & $> 5\times10^{49}$ on-axis & 4.0--190 & \\
\multicolumn{5}{l}{All merger GRBs} \\
\quad All & On-axis & $> 10^{47}$ & 3.8--200 & 4.8--10 \\
\quad Bright & On-axis & $> 5\times10^{49}$ & 0.36--5.4 & 0.57--1.4 \\
\quad Faint & On-axis & $10^{47}$--$5\times10^{49}$ & 3.3--200 & 4.2--8.8 \\
\quad Bright & Corrected & $> 5\times10^{49}$ & $>$3.5--53 & $>$5.6--14 \\
\quad Structured jets & Corrected & $> 5\times10^{49}$ on-axis & 5.3--200 & \\
Ultra-long GRBs & On-axis & $> 10^{47}$ & 0.026--0.22 & 0.11 \\
Magnetar giant flares & On-axis & $> 10^{45}$ & (1.6--5.5)$\times10^{5}$ & $3.1\times10^{5}$ \\
\hline
\end{tabular}
\end{table}

\subsection{Collapsars}
The rate of bright collapsars is 0.045--0.56~Gpc$^{-3}$~yr$^{-1}$, with best rates of 0.053--0.14~Gpc$^{-3}$~yr$^{-1}$. These bursts dominate the GBM and BAT samples, making this the best measured rate in this work. To correct for collimation we average $1-\cos\theta_j$ over the log-normal distribution of opening angles of \citet{2016ApJ...818...18G}, whose mean of $8.4^\circ$ matches the $8.7^\circ$ of \citet{2013MNRAS.428.1410G}. The corresponding collimation-corrected rate of collapsar jets for bright GRBs is 2.2--27~Gpc$^{-3}$~yr$^{-1}$, with best rates of 2.6--6.9~Gpc$^{-3}$~yr$^{-1}$. The total rate is 1.9--290~Gpc$^{-3}$~yr$^{-1}$, dominated by faint bursts. The lower end is set by the need to explain the faint burst GRB~171205A and the upper end is set by the faint share of nearby collapsars. The upper end also depends on the redshift evolution, falling from 290 to 39~Gpc$^{-3}$~yr$^{-1}$ as $\delta$ increases from 0.25 to 2.25.

Our tests constrain the evolution itself only weakly. No model is viable with $\delta = 0$ or $\delta = 2.5$, while values of 0.5 to 2.0 are viable for every star formation history. Every nearby merger share from 20\% to 70\% is also viable. Inclusion of metallicity evolution models may provide a more constrained rate. 

\subsection{Merger-Origin Long GRBs}
The rate of merger-origin long GRBs is 0.091--15~Gpc$^{-3}$~yr$^{-1}$, of which 0.017--0.89~Gpc$^{-3}$~yr$^{-1}$ is bright, with best rates of 0.43--3.2 and 0.058--0.43~Gpc$^{-3}$~yr$^{-1}$. The range is wide as it inherits two assumptions. Their luminosity function is borrowed from short GRBs at the adopted normalization of the short $E_{\rm peak}$--$L$ relation, and the steepest of the three shapes sets the upper end. The rate also scales with the nearby long GRB merger share, and the lower end is set by the smallest share we consider. The longer delay times expected for mergers involving a white dwarf raise these rates by up to a factor of two. If these bursts share the jets of short GRBs, the same correction as in Section~\ref{sec:short-results} gives a rate of jets of at least 0.17--8.8~Gpc$^{-3}$~yr$^{-1}$. In the structured jet models the total rate of these jets is 1.3--16~Gpc$^{-3}$~yr$^{-1}$.

\subsection{Short GRBs} \label{sec:short-results}
The rate of bright short GRBs from neutron star mergers is 0.34--4.5~Gpc$^{-3}$~yr$^{-1}$, with best rates of 0.51--0.96~Gpc$^{-3}$~yr$^{-1}$. To correct for collimation we give a lower limit by taking every jet to be $26^\circ$, the upper end of \citet{2015ApJ...815..102F}, which gives a correction of 9.9. The corresponding rate of merger jets is at least 3.4--44~Gpc$^{-3}$~yr$^{-1}$. The total rate is 3.7--190~Gpc$^{-3}$~yr$^{-1}$, with best rates of 4.4--7.1~Gpc$^{-3}$~yr$^{-1}$. GRB data do not bound the upper end, which comes from the gravitational-wave limit. These ranges include the uncertainty on the normalization of the short $E_{\rm peak}$--$L$ relation of Equation~\ref{eq:muE-short}, which we vary over its uncertainty, from 1180 to 1700~keV, for one star formation history. This normalization sets the upper end of the bright rate, which is 0.94~Gpc$^{-3}$~yr$^{-1}$ at 1180~keV and 4.5~Gpc$^{-3}$~yr$^{-1}$ at 1700~keV. This range precludes strong constraints on the delay time distribution.

\subsection{Magnetar Giant Flares}
We refit the rate of magnetar giant flares with our own model of detection efficiency. We keep the population of \citet{2026A&A...710A.139T}, being their energy distribution, host galaxies, and weighting by star formation. We replace their detection model with the 64~ms peak flux, our GBM trigger efficiency, and our 59.0\% chance of GBM observing a burst. Fitting the nine confirmed flares gives 0.029 flares per solar mass of star formation, or a local rate of $3.1\times10^{5}$~Gpc$^{-3}$~yr$^{-1}$ above $10^{45}$~erg~s$^{-1}$, with a 90\% interval of 1.6--$5.5\times10^{5}$~Gpc$^{-3}$~yr$^{-1}$. Giant flares are then 2\% of the GBM short sample above our completeness threshold.

\subsection{Ultra-Long GRBs}
The rate of ultra-long GRBs is 0.11~Gpc$^{-3}$~yr$^{-1}$ above $10^{47}$~erg~s$^{-1}$, with a range of 0.026--0.22~Gpc$^{-3}$~yr$^{-1}$ from the uncertainty on the BAT and Konus-Wind counts. They are 0.5\% of the GBM long sample.

\subsection{Structured Jets}
Structured jets do not appear to significantly affect inferred rates. The on-axis rates of the viable structured models are 1.3--11~Gpc$^{-3}$~yr$^{-1}$ for collapsars, of which 0.071--0.39~Gpc$^{-3}$~yr$^{-1}$ is bright, and 0.19--9.8~Gpc$^{-3}$~yr$^{-1}$ for merger-origin long GRBs, of which 0.033--0.45~Gpc$^{-3}$~yr$^{-1}$ is bright. For short GRBs they are 2.0--130~Gpc$^{-3}$~yr$^{-1}$, of which 0.099--3.2~Gpc$^{-3}$~yr$^{-1}$ is bright.

With GRB~100316D added to the nearby jetted collapsars, none of the structures we explore remains viable. Our search of jet structures is not exhaustive, so we do not take this as excluding an off-axis origin for the faintest collapsars. Of the spectral variants, the soft variant remains viable while the hard variant does not.


\section{Conclusion} \label{sec:conclusion}
We have mapped the local rates of GRB subpopulations with a holistic approach. Forward models of each population are normalized to the \Fermi-GBM flux distributions, and are kept only if they also match samples of redshifts, luminosities, and peak energies, and respect the rates of supernovae and neutron star mergers measured by other surveys. As our goal is the full range of rates the data allow, we report the span of the viable models rather than a single fit.

The rate of bright collapsars is the best measured, being 0.045--0.56~Gpc$^{-3}$~yr$^{-1}$ on-axis, or 2.2--27~Gpc$^{-3}$~yr$^{-1}$ when corrected for collimation. The total rate of collapsars is far less certain at 1.9--290~Gpc$^{-3}$~yr$^{-1}$, as it is dominated by faint bursts which are seen only nearby. Merger-origin long GRBs occur at 0.091--15~Gpc$^{-3}$~yr$^{-1}$, a wide range as their luminosity function is borrowed from short GRBs and the nearby fraction of long GRBs is still uncertain. For short GRBs from neutron star mergers the bright rate is 0.34--4.5~Gpc$^{-3}$~yr$^{-1}$, while the total rate is bounded from above only by the gravitational-wave merger rate. We also provide a rate of magnetar giant flares, refit with our own model of the GBM detection efficiency, and a rate of ultra-long GRBs. These rates are largely insensitive to the choice of star formation history and cosmologies, and to whether faint bursts are treated as a separate population or as off-axis views of structured jets.

The widest ranges identify where new data are most needed. The number of faint collapsars rests on a handful of nearby bursts and on how completely such events are recovered, which may be provided for with the samples of Einstein Probe and SVOM. Merger-origin long GRBs need enough events to measure their own luminosity function and their share of nearby long GRBs. The faint end of the short GRB population needs either a sample with complete redshifts or a tighter gravitational-wave merger rate, and the bright end a better calibrated relation between peak energy and luminosity. Lastly, the collimation-corrected rates of every population remain limited by our knowledge of jet opening angles.

These rates are inputs to the questions which motivated this work, being the progenitors of each population, the origin of the heavy elements, and the design of future gravitational-wave and gamma-ray observatories. As new samples arrive, the approach here can be repeated to narrow these ranges. Additionally, the modeling framework can be used for physically motivated assumptions for greater scientific inference. This will be the subject of future work.

\acknowledgments
This research was supported by NASA through the 80NSSC25K7866 grant. This research has made use of data provided by the High Energy Astrophysics Science Archive Research Center (HEASARC), which is a service of the Astrophysics Science Division at NASA/GSFC, of the General Coordinates Network, and of NASA's Astrophysics Data System Bibliographic Services. Portions of this research were conducted with high performance computing resources provided by Louisiana State University.

The author utilized Claude, a large language model developed by Anthropic, in this work. It was utilized to merge existing code bases, to generate code to emulate published literature, to ensure alignment of the code with the written text, and to draft and edit portions of the paper text. The author directed the analysis, reviewed the code, results, and text, and takes full responsibility for the content of this paper.

All data utilized are public, and are taken from the catalogs and circulars cited in Section~\ref{sec:data}. The code and the model outputs behind the reported rates will be released upon publication.

\bibliography{bibliography}

@ARTICLE{1973ApJ...182L..85K,
       author = {{Klebesadel}, Ray W. and {Strong}, Ian B. and {Olson}, Roy A.},
        title = "{Observations of Gamma-Ray Bursts of Cosmic Origin}",
      journal = {\apjl},
         year = 1973,
        month = jun,
       volume = {182},
        pages = {L85},
          doi = {10.1086/181225},
       adsurl = {https://ui.adsabs.harvard.edu/abs/1973ApJ...182L..85K}
}

@ARTICLE{2015PhR...561....1K,
       author = {{Kumar}, Pawan and {Zhang}, Bing},
        title = "{The physics of gamma-ray bursts \& relativistic jets}",
      journal = {\physrep},
         year = 2015,
        month = feb,
       volume = {561},
        pages = {1-109},
          doi = {10.1016/j.physrep.2014.09.008},
archivePrefix = {arXiv},
       eprint = {1410.0679},
 primaryClass = {astro-ph.HE},
       adsurl = {https://ui.adsabs.harvard.edu/abs/2015PhR...561....1K}
}

@ARTICLE{1999ApJ...518..356P,
       author = {{Popham}, Robert and {Woosley}, S.~E. and {Fryer}, Chris},
        title = "{Hyperaccreting Black Holes and Gamma-Ray Bursts}",
      journal = {\apj},
         year = 1999,
        month = jun,
       volume = {518},
       number = {1},
        pages = {356-374},
          doi = {10.1086/307259},
archivePrefix = {arXiv},
       eprint = {astro-ph/9807028},
 primaryClass = {astro-ph},
       adsurl = {https://ui.adsabs.harvard.edu/abs/1999ApJ...518..356P}
}

@ARTICLE{2020ApJ...893...46V,
       author = {{von Kienlin}, A. and {Meegan}, C.~A. and {Paciesas}, W.~S. and {Bhat}, P.~N. and {Bissaldi}, E. and {Briggs}, M.~S. and {Burns}, E. and {Cleveland}, W.~H. and {Gibby}, M.~H. and {Giles}, M.~M. and {Goldstein}, A. and {Hamburg}, R. and {Hui}, C.~M. and {Kocevski}, D. and {Mailyan}, B. and {Malacaria}, C. and {Poolakkil}, S. and {Preece}, R.~D. and {Roberts}, O.~J. and {Veres}, P. and {Wilson-Hodge}, C.~A.},
        title = "{The Fourth Fermi-GBM Gamma-Ray Burst Catalog: A Decade of Data}",
      journal = {\apj},
         year = 2020,
        month = apr,
       volume = {893},
       number = {1},
          eid = {46},
        pages = {46},
          doi = {10.3847/1538-4357/ab7a18},
archivePrefix = {arXiv},
       eprint = {2002.11460},
 primaryClass = {astro-ph.HE},
       adsurl = {https://ui.adsabs.harvard.edu/abs/2020ApJ...893...46V}
}

@ARTICLE{2016ApJ...829....7L,
       author = {{Lien}, Amy and {Sakamoto}, Takanori and {Barthelmy}, Scott D. and {Baumgartner}, Wayne H. and {Cannizzo}, John K. and {Chen}, Kevin and {Collins}, Nicholas R. and {Cummings}, Jay R. and {Gehrels}, Neil and {Krimm}, Hans A. and {Markwardt}, Craig. B. and {Palmer}, David M. and {Stamatikos}, Michael and {Troja}, Eleonora and {Ukwatta}, T.~N.},
        title = "{The Third Swift Burst Alert Telescope Gamma-Ray Burst Catalog}",
      journal = {\apj},
         year = 2016,
        month = sep,
       volume = {829},
       number = {1},
          eid = {7},
        pages = {7},
          doi = {10.3847/0004-637X/829/1/7},
archivePrefix = {arXiv},
       eprint = {1606.01956},
 primaryClass = {astro-ph.HE},
       adsurl = {https://ui.adsabs.harvard.edu/abs/2016ApJ...829....7L}
}

@ARTICLE{1997ApJ...476..232M,
       author = {{M{\'e}sz{\'a}ros}, P. and {Rees}, M.~J.},
        title = "{Optical and Long-Wavelength Afterglow from Gamma-Ray Bursts}",
      journal = {\apj},
         year = 1997,
        month = feb,
       volume = {476},
       number = {1},
        pages = {232-237},
          doi = {10.1086/303625},
archivePrefix = {arXiv},
       eprint = {astro-ph/9606043},
 primaryClass = {astro-ph},
       adsurl = {https://ui.adsabs.harvard.edu/abs/1997ApJ...476..232M}
}

@ARTICLE{2006ARA&A..44..507W,
       author = {{Woosley}, S.~E. and {Bloom}, J.~S.},
        title = "{The Supernova Gamma-Ray Burst Connection}",
      journal = {\araa},
         year = 2006,
        month = sep,
       volume = {44},
       number = {1},
        pages = {507-556},
          doi = {10.1146/annurev.astro.43.072103.150558},
archivePrefix = {arXiv},
       eprint = {astro-ph/0609142},
 primaryClass = {astro-ph},
       adsurl = {https://ui.adsabs.harvard.edu/abs/2006ARA&A..44..507W}
}

@ARTICLE{2020LRR....23....1M,
       author = {{Metzger}, Brian D.},
        title = "{Kilonovae}",
      journal = {Living Reviews in Relativity},
         year = 2020,
        month = dec,
       volume = {23},
       number = {1},
          eid = {1},
        pages = {1},
          doi = {10.1007/s41114-019-0024-0},
archivePrefix = {arXiv},
       eprint = {1910.01617},
 primaryClass = {astro-ph.HE},
       adsurl = {https://ui.adsabs.harvard.edu/abs/2020LRR....23....1M}
}

@ARTICLE{1993ApJ...405..273W,
       author = {{Woosley}, S.~E.},
        title = "{Gamma-Ray Bursts from Stellar Mass Accretion Disks around Black Holes}",
      journal = {\apj},
         year = 1993,
        month = mar,
       volume = {405},
        pages = {273},
          doi = {10.1086/172359},
       adsurl = {https://ui.adsabs.harvard.edu/abs/1993ApJ...405..273W}
}

@ARTICLE{2005A&A...443..643Y,
       author = {{Yoon}, S.-C. and {Langer}, N.},
        title = "{Evolution of rapidly rotating metal-poor massive stars towards gamma-ray bursts}",
      journal = {\aap},
         year = 2005,
        month = nov,
       volume = {443},
       number = {2},
        pages = {643-648},
          doi = {10.1051/0004-6361:20054030},
archivePrefix = {arXiv},
       eprint = {astro-ph/0508242},
 primaryClass = {astro-ph},
       adsurl = {https://ui.adsabs.harvard.edu/abs/2005A&A...443..643Y}
}

@ARTICLE{2017AdAst2017E...5C,
       author = {{Cano}, Zach and {Wang}, Shan-Qin and {Dai}, Zi-Gao and {Wu}, Xue-Feng},
        title = "{The Observer's Guide to the Gamma-Ray Burst Supernova Connection}",
      journal = {Advances in Astronomy},
         year = 2017,
        month = jan,
       volume = {2017},
          eid = {8929054},
        pages = {8929054},
          doi = {10.1155/2017/8929054},
archivePrefix = {arXiv},
       eprint = {1604.03549},
 primaryClass = {astro-ph.HE},
       adsurl = {https://ui.adsabs.harvard.edu/abs/2017AdAst2017E...5C}
}

@ARTICLE{2020A&A...641A...6P,
       author = {{Planck Collaboration} and {Aghanim}, N. and {Akrami}, Y. and {Ashdown}, M. and {Aumont}, J. and {Baccigalupi}, C. and {Ballardini}, M. and {Banday}, A.~J. and {Barreiro}, R.~B. and {Bartolo}, N. and {Basak}, S. and {Battye}, R. and {Benabed}, K. and {Bernard}, J.-P. and {Bersanelli}, M. and {Bielewicz}, P. and {Bock}, J.~J. and {Bond}, J.~R. and {Borrill}, J. and {Bouchet}, F.~R. and {Boulanger}, F. and {Bucher}, M. and {Burigana}, C. and {Butler}, R.~C. and {Calabrese}, E. and {Cardoso}, J.-F. and {Carron}, J. and {Challinor}, A. and {Chiang}, H.~C. and {Chluba}, J. and {Colombo}, L.~P.~L. and {Combet}, C. and {Contreras}, D. and {Crill}, B.~P. and {Cuttaia}, F. and {de Bernardis}, P. and {de Zotti}, G. and {Delabrouille}, J. and {Delouis}, J.-M. and {Di Valentino}, E. and {Diego}, J.~M. and {Dor{\'e}}, O. and {Douspis}, M. and {Ducout}, A. and {Dupac}, X. and {Dusini}, S. and {Efstathiou}, G. and {Elsner}, F. and {En{\ss}lin}, T.~A. and {Eriksen}, H.~K. and {Fantaye}, Y. and {Farhang}, M. and {Fergusson}, J. and {Fernandez-Cobos}, R. and {Finelli}, F. and {Forastieri}, F. and {Frailis}, M. and {Fraisse}, A.~A. and {Franceschi}, E. and {Frolov}, A. and {Galeotta}, S. and {Galli}, S. and {Ganga}, K. and {G{\'e}nova-Santos}, R.~T. and {Gerbino}, M. and {Ghosh}, T. and {Gonz{\'a}lez-Nuevo}, J. and {G{\'o}rski}, K.~M. and {Gratton}, S. and {Gruppuso}, A. and {Gudmundsson}, J.~E. and {Hamann}, J. and {Handley}, W. and {Hansen}, F.~K. and {Herranz}, D. and {Hildebrandt}, S.~R. and {Hivon}, E. and {Huang}, Z. and {Jaffe}, A.~H. and {Jones}, W.~C. and {Karakci}, A. and {Keih{\"a}nen}, E. and {Keskitalo}, R. and {Kiiveri}, K. and {Kim}, J. and {Kisner}, T.~S. and {Knox}, L. and {Krachmalnicoff}, N. and {Kunz}, M. and {Kurki-Suonio}, H. and {Lagache}, G. and {Lamarre}, J.-M. and {Lasenby}, A. and {Lattanzi}, M. and {Lawrence}, C.~R. and {Le Jeune}, M. and {Lemos}, P. and {Lesgourgues}, J. and {Levrier}, F. and {Lewis}, A. and {Liguori}, M. and {Lilje}, P.~B. and {Lilley}, M. and {Lindholm}, V. and {L{\'o}pez-Caniego}, M. and {Lubin}, P.~M. and {Ma}, Y.-Z. and {Mac{\'\i}as-P{\'e}rez}, J.~F. and {Maggio}, G. and {Maino}, D. and {Mandolesi}, N. and {Mangilli}, A. and {Marcos-Caballero}, A. and {Maris}, M. and {Martin}, P.~G. and {Martinelli}, M. and {Mart{\'\i}nez-Gonz{\'a}lez}, E. and {Matarrese}, S. and {Mauri}, N. and {McEwen}, J.~D. and {Meinhold}, P.~R. and {Melchiorri}, A. and {Mennella}, A. and {Migliaccio}, M. and {Millea}, M. and {Mitra}, S. and {Miville-Desch{\^e}nes}, M.-A. and {Molinari}, D. and {Montier}, L. and {Morgante}, G. and {Moss}, A. and {Natoli}, P. and {N{\o}rgaard-Nielsen}, H.~U. and {Pagano}, L. and {Paoletti}, D. and {Partridge}, B. and {Patanchon}, G. and {Peiris}, H.~V. and {Perrotta}, F. and {Pettorino}, V. and {Piacentini}, F. and {Polastri}, L. and {Polenta}, G. and {Puget}, J.-L. and {Rachen}, J.~P. and {Reinecke}, M. and {Remazeilles}, M. and {Renzi}, A. and {Rocha}, G. and {Rosset}, C. and {Roudier}, G. and {Rubi{\~n}o-Mart{\'\i}n}, J.~A. and {Ruiz-Granados}, B. and {Salvati}, L. and {Sandri}, M. and {Savelainen}, M. and {Scott}, D. and {Shellard}, E.~P.~S. and {Sirignano}, C. and {Sirri}, G. and {Spencer}, L.~D. and {Sunyaev}, R. and {Suur-Uski}, A.-S. and {Tauber}, J.~A. and {Tavagnacco}, D. and {Tenti}, M. and {Toffolatti}, L. and {Tomasi}, M. and {Trombetti}, T. and {Valenziano}, L. and {Valiviita}, J. and {Van Tent}, B. and {Vibert}, L. and {Vielva}, P. and {Villa}, F. and {Vittorio}, N. and {Wandelt}, B.~D. and {Wehus}, I.~K. and {White}, M. and {White}, S.~D.~M. and {Zacchei}, A. and {Zonca}, A.},
        title = "{Planck 2018 results. VI. Cosmological parameters}",
      journal = {\aap},
         year = 2020,
        month = sep,
       volume = {641},
          eid = {A6},
        pages = {A6},
          doi = {10.1051/0004-6361/201833910},
archivePrefix = {arXiv},
       eprint = {1807.06209},
 primaryClass = {astro-ph.CO},
       adsurl = {https://ui.adsabs.harvard.edu/abs/2020A&A...641A...6P}
}

@ARTICLE{1986ApJ...308L..43P,
       author = {{Paczynski}, B.},
        title = "{Gamma-ray bursters at cosmological distances}",
      journal = {\apjl},
         year = 1986,
        month = sep,
       volume = {308},
        pages = {L43-L46},
          doi = {10.1086/184740},
       adsurl = {https://ui.adsabs.harvard.edu/abs/1986ApJ...308L..43P}
}

@ARTICLE{1989Natur.340..126E,
       author = {{Eichler}, David and {Livio}, Mario and {Piran}, Tsvi and {Schramm}, David N.},
        title = "{Nucleosynthesis, neutrino bursts and {\ensuremath{\gamma}}-rays from coalescing neutron stars}",
      journal = {\nat},
         year = 1989,
        month = jul,
       volume = {340},
       number = {6229},
        pages = {126-128},
          doi = {10.1038/340126a0},
       adsurl = {https://ui.adsabs.harvard.edu/abs/1989Natur.340..126E}
}

@ARTICLE{2022ApJ...940...57N,
       author = {{Nugent}, Anya E. and {Fong}, Wen-Fai and {Dong}, Yuxin and {Leja}, Joel and {Berger}, Edo and {Zevin}, Michael and {Chornock}, Ryan and {Cobb}, Bethany E. and {Kelley}, Luke Zoltan and {Kilpatrick}, Charles D. and {Levan}, Andrew and {Margutti}, Raffaella and {Paterson}, Kerry and {Perley}, Daniel and {Escorial}, Alicia Rouco and {Smith}, Nathan and {Tanvir}, Nial},
        title = "{Short GRB Host Galaxies. II. A Legacy Sample of Redshifts, Stellar Population Properties, and Implications for Their Neutron Star Merger Origins}",
      journal = {\apj},
         year = 2022,
        month = nov,
       volume = {940},
       number = {1},
          eid = {57},
        pages = {57},
          doi = {10.3847/1538-4357/ac91d1},
archivePrefix = {arXiv},
       eprint = {2206.01764},
 primaryClass = {astro-ph.GA},
       adsurl = {https://ui.adsabs.harvard.edu/abs/2022ApJ...940...57N}
}

@ARTICLE{2022ApJ...940...56F,
       author = {{Fong}, Wen-fai and {Nugent}, Anya E. and {Dong}, Yuxin and {Berger}, Edo and {Paterson}, Kerry and {Chornock}, Ryan and {Levan}, Andrew and {Blanchard}, Peter and {Alexander}, Kate D. and {Andrews}, Jennifer and {Cobb}, Bethany E. and {Cucchiara}, Antonino and {Fox}, Derek and {Fryer}, Chris L. and {Gordon}, Alexa C. and {Kilpatrick}, Charles D. and {Lunnan}, Ragnhild and {Margutti}, Raffaella and {Miller}, Adam and {Milne}, Peter and {Nicholl}, Matt and {Perley}, Daniel and {Rastinejad}, Jillian and {Escorial}, Alicia Rouco and {Schroeder}, Genevieve and {Smith}, Nathan and {Tanvir}, Nial and {Terreran}, Giacomo},
        title = "{Short GRB Host Galaxies. I. Photometric and Spectroscopic Catalogs, Host Associations, and Galactocentric Offsets}",
      journal = {\apj},
         year = 2022,
        month = nov,
       volume = {940},
       number = {1},
          eid = {56},
        pages = {56},
          doi = {10.3847/1538-4357/ac91d0},
archivePrefix = {arXiv},
       eprint = {2206.01763},
 primaryClass = {astro-ph.GA},
       adsurl = {https://ui.adsabs.harvard.edu/abs/2022ApJ...940...56F}
}

@ARTICLE{2022MNRAS.515.4890O,
       author = {{O'Connor}, B. and {Troja}, E. and {Dichiara}, S. and {Beniamini}, P. and {Cenko}, S.~B. and {Kouveliotou}, C. and {Gonz{\'a}lez}, J.~B. and {Durbak}, J. and {Gatkine}, P. and {Kutyrev}, A. and {Sakamoto}, T. and {S{\'a}nchez-Ram{\'\i}rez}, R. and {Veilleux}, S.},
        title = "{A deep survey of short GRB host galaxies over z 0-2: implications for offsets, redshifts, and environments}",
      journal = {\mnras},
         year = 2022,
        month = oct,
       volume = {515},
       number = {4},
        pages = {4890-4928},
          doi = {10.1093/mnras/stac1982},
archivePrefix = {arXiv},
       eprint = {2204.09059},
 primaryClass = {astro-ph.HE},
       adsurl = {https://ui.adsabs.harvard.edu/abs/2022MNRAS.515.4890O}
}

@ARTICLE{2015ApJ...815..102F,
       author = {{Fong}, W. and {Berger}, E. and {Margutti}, R. and {Zauderer}, B.~A.},
        title = "{A Decade of Short-duration Gamma-Ray Burst Broadband Afterglows: Energetics, Circumburst Densities, and Jet Opening Angles}",
      journal = {\apj},
         year = 2015,
        month = dec,
       volume = {815},
       number = {2},
          eid = {102},
        pages = {102},
          doi = {10.1088/0004-637X/815/2/102},
archivePrefix = {arXiv},
       eprint = {1509.02922},
 primaryClass = {astro-ph.HE},
       adsurl = {https://ui.adsabs.harvard.edu/abs/2015ApJ...815..102F}
}

@ARTICLE{2006ApJ...648.1110B,
       author = {{Belczynski}, Krzysztof and {Perna}, Rosalba and {Bulik}, Tomasz and {Kalogera}, Vassiliki and {Ivanova}, Natalia and {Lamb}, Donald Q.},
        title = "{A Study of Compact Object Mergers as Short Gamma-Ray Burst Progenitors}",
      journal = {\apj},
         year = 2006,
        month = sep,
       volume = {648},
       number = {2},
        pages = {1110-1116},
          doi = {10.1086/505169},
archivePrefix = {arXiv},
       eprint = {astro-ph/0601458},
 primaryClass = {astro-ph},
       adsurl = {https://ui.adsabs.harvard.edu/abs/2006ApJ...648.1110B}
}

@ARTICLE{2022ApJ...940L..18Z,
       author = {{Zevin}, Michael and {Nugent}, Anya E. and {Adhikari}, Susmita and {Fong}, Wen-fai and {Holz}, Daniel E. and {Kelley}, Luke Zoltan},
        title = "{Observational Inference on the Delay Time Distribution of Short Gamma-Ray Bursts}",
      journal = {\apjl},
         year = 2022,
        month = nov,
       volume = {940},
       number = {1},
          eid = {L18},
        pages = {L18},
          doi = {10.3847/2041-8213/ac91cd},
archivePrefix = {arXiv},
       eprint = {2206.02814},
 primaryClass = {astro-ph.HE},
       adsurl = {https://ui.adsabs.harvard.edu/abs/2022ApJ...940L..18Z}
}

@ARTICLE{1999ApJ...526..152F,
       author = {{Fryer}, Chris L. and {Woosley}, S.~E. and {Hartmann}, Dieter H.},
        title = "{Formation Rates of Black Hole Accretion Disk Gamma-Ray Bursts}",
      journal = {\apj},
         year = 1999,
        month = nov,
       volume = {526},
       number = {1},
        pages = {152-177},
          doi = {10.1086/307992},
archivePrefix = {arXiv},
       eprint = {astro-ph/9904122},
 primaryClass = {astro-ph},
       adsurl = {https://ui.adsabs.harvard.edu/abs/1999ApJ...526..152F}
}

@ARTICLE{2017ApJ...848L..13A,
       author = {{Abbott}, B.~P. and {Abbott}, R. and {Abbott}, T.~D. and {Acernese}, F. and {Ackley}, K. and {Adams}, C. and {Adams}, T. and {Addesso}, P. and {Adhikari}, R.~X. and {Adya}, V.~B. and {Affeldt}, C. and {Afrough}, M. and {Agarwal}, B. and {Agathos}, M. and {Agatsuma}, K. and {Aggarwal}, N. and {Aguiar}, O.~D. and {Aiello}, L. and {Ain}, A. and {Ajith}, P. and {Allen}, B. and {Allen}, G. and {Allocca}, A. and {Aloy}, M.~A. and {Altin}, P.~A. and {Amato}, A. and {Ananyeva}, A. and {Anderson}, S.~B. and {Anderson}, W.~G. and {Angelova}, S.~V. and {Antier}, S. and {Appert}, S. and {Arai}, K. and {Araya}, M.~C. and {Areeda}, J.~S. and {Arnaud}, N. and {Arun}, K.~G. and {Ascenzi}, S. and {Ashton}, G. and {Ast}, M. and {Aston}, S.~M. and {Astone}, P. and {Atallah}, D.~V. and {Aufmuth}, P. and {Aulbert}, C. and {AultONeal}, K. and {Austin}, C. and {Avila-Alvarez}, A. and {Babak}, S. and {Bacon}, P. and {Bader}, M.~K.~M. and {Bae}, S. and {Baker}, P.~T. and {Baldaccini}, F. and {Ballardin}, G. and {Ballmer}, S.~W. and {Banagiri}, S. and {Barayoga}, J.~C. and {Barclay}, S.~E. and {Barish}, B.~C. and {Barker}, D. and {Barkett}, K. and {Barone}, F. and {Barr}, B. and {Barsotti}, L. and {Barsuglia}, M. and {Barta}, D. and {Bartlett}, J. and {Bartos}, I. and {Bassiri}, R. and {Basti}, A. and {Batch}, J.~C. and {Bawaj}, M. and {Bayley}, J.~C. and {Bazzan}, M. and {B{\'e}csy}, B. and {Beer}, C. and {Bejger}, M. and {Belahcene}, I. and {Bell}, A.~S. and {Berger}, B.~K. and {Bergmann}, G. and {Bero}, J.~J. and {Berry}, C.~P.~L. and {Bersanetti}, D. and {Bertolini}, A. and {Betzwieser}, J. and {Bhagwat}, S. and {Bhandare}, R. and {Bilenko}, I.~A. and {Billingsley}, G. and {Billman}, C.~R. and {Birch}, J. and {Birney}, R. and {Birnholtz}, O. and {Biscans}, S. and {Biscoveanu}, S. and {Bisht}, A. and {Bitossi}, M. and {Biwer}, C. and {Bizouard}, M.~A. and {Blackburn}, J.~K. and {Blackman}, J. and {Blair}, C.~D. and {Blair}, D.~G. and {Blair}, R.~M. and {Bloemen}, S. and {Bock}, O. and {Bode}, N. and {Boer}, M. and {Bogaert}, G. and {Bohe}, A. and {Bondu}, F. and {Bonilla}, E. and {Bonnand}, R. and {Boom}, B.~A. and {Bork}, R. and {Boschi}, V. and {Bose}, S. and {Bossie}, K. and {Bouffanais}, Y. and {Bozzi}, A. and {Bradaschia}, C. and {Brady}, P.~R. and {Branchesi}, M. and {Brau}, J.~E. and {Briant}, T. and {Brillet}, A. and {Brinkmann}, M. and {Brisson}, V. and {Brockill}, P. and {Broida}, J.~E. and {Brooks}, A.~F. and {Brown}, D.~A. and {Brown}, D.~D. and {Brunett}, S. and {Buchanan}, C.~C. and {Buikema}, A. and {Bulik}, T. and {Bulten}, H.~J. and {Buonanno}, A. and {Buskulic}, D. and {Buy}, C. and {Byer}, R.~L. and {Cabero}, M. and {Cadonati}, L. and {Cagnoli}, G. and {Cahillane}, C. and {Calder{\'o}n Bustillo}, J. and {Callister}, T.~A. and {Calloni}, E. and {Camp}, J.~B. and {Canepa}, M. and {Canizares}, P. and {Cannon}, K.~C. and {Cao}, H. and {Cao}, J. and {Capano}, C.~D. and {Capocasa}, E. and {Carbognani}, F. and {Caride}, S. and {Carney}, M.~F. and {Casanueva Diaz}, J. and {Casentini}, C. and {Caudill}, S. and {Cavagli{\`a}}, M. and {Cavalier}, F. and {Cavalieri}, R. and {Cella}, G. and {Cepeda}, C.~B. and {Cerd{\'a}-Dur{\'a}n}, P. and {Cerretani}, G. and {Cesarini}, E. and {Chamberlin}, S.~J. and {Chan}, M. and {Chao}, S. and {Charlton}, P. and {Chase}, E. and {Chassande-Mottin}, E. and {Chatterjee}, D. and {Chatziioannou}, K. and {Cheeseboro}, B.~D. and {Chen}, H.~Y. and {Chen}, X. and {Chen}, Y. and {Cheng}, H.-P. and {Chia}, H. and {Chincarini}, A. and {Chiummo}, A. and {Chmiel}, T. and {Cho}, H.~S. and {Cho}, M. and {Chow}, J.~H. and {Christensen}, N. and {Chu}, Q. and {Chua}, A.~J.~K. and {Chua}, S. and {Chung}, A.~K.~W. and {Chung}, S. and {Ciani}, G.},
        title = "{Gravitational Waves and Gamma-Rays from a Binary Neutron Star Merger: GW170817 and GRB 170817A}",
      journal = {\apjl},
         year = 2017,
        month = oct,
       volume = {848},
       number = {2},
          eid = {L13},
        pages = {L13},
          doi = {10.3847/2041-8213/aa920c},
archivePrefix = {arXiv},
       eprint = {1710.05834},
 primaryClass = {astro-ph.HE},
       adsurl = {https://ui.adsabs.harvard.edu/abs/2017ApJ...848L..13A}
}

@ARTICLE{2017ApJ...848L..14G,
       author = {{Goldstein}, A. and {Veres}, P. and {Burns}, E. and {Briggs}, M.~S. and {Hamburg}, R. and {Kocevski}, D. and {Wilson-Hodge}, C.~A. and {Preece}, R.~D. and {Poolakkil}, S. and {Roberts}, O.~J. and {Hui}, C.~M. and {Connaughton}, V. and {Racusin}, J. and {von Kienlin}, A. and {Dal Canton}, T. and {Christensen}, N. and {Littenberg}, T. and {Siellez}, K. and {Blackburn}, L. and {Broida}, J. and {Bissaldi}, E. and {Cleveland}, W.~H. and {Gibby}, M.~H. and {Giles}, M.~M. and {Kippen}, R.~M. and {McBreen}, S. and {McEnery}, J. and {Meegan}, C.~A. and {Paciesas}, W.~S. and {Stanbro}, M.},
        title = "{An Ordinary Short Gamma-Ray Burst with Extraordinary Implications: Fermi-GBM Detection of GRB 170817A}",
      journal = {\apjl},
         year = 2017,
        month = oct,
       volume = {848},
       number = {2},
          eid = {L14},
        pages = {L14},
          doi = {10.3847/2041-8213/aa8f41},
archivePrefix = {arXiv},
       eprint = {1710.05446},
 primaryClass = {astro-ph.HE},
       adsurl = {https://ui.adsabs.harvard.edu/abs/2017ApJ...848L..14G}
}

@ARTICLE{2017ApJ...848L..15S,
       author = {{Savchenko}, V. and {Ferrigno}, C. and {Kuulkers}, E. and {Bazzano}, A. and {Bozzo}, E. and {Brandt}, S. and {Chenevez}, J. and {Courvoisier}, T.~J.-L. and {Diehl}, R. and {Domingo}, A. and {Hanlon}, L. and {Jourdain}, E. and {von Kienlin}, A. and {Laurent}, P. and {Lebrun}, F. and {Lutovinov}, A. and {Martin-Carrillo}, A. and {Mereghetti}, S. and {Natalucci}, L. and {Rodi}, J. and {Roques}, J.-P. and {Sunyaev}, R. and {Ubertini}, P.},
        title = "{INTEGRAL Detection of the First Prompt Gamma-Ray Signal Coincident with the Gravitational-wave Event GW170817}",
      journal = {\apjl},
         year = 2017,
        month = oct,
       volume = {848},
       number = {2},
          eid = {L15},
        pages = {L15},
          doi = {10.3847/2041-8213/aa8f94},
archivePrefix = {arXiv},
       eprint = {1710.05449},
 primaryClass = {astro-ph.HE},
       adsurl = {https://ui.adsabs.harvard.edu/abs/2017ApJ...848L..15S}
}

@ARTICLE{1998ApJ...507L..59L,
       author = {{Li}, Li-Xin and {Paczy{\'n}ski}, Bohdan},
        title = "{Transient Events from Neutron Star Mergers}",
      journal = {\apjl},
         year = 1998,
        month = nov,
       volume = {507},
       number = {1},
        pages = {L59-L62},
          doi = {10.1086/311680},
archivePrefix = {arXiv},
       eprint = {astro-ph/9807272},
 primaryClass = {astro-ph},
       adsurl = {https://ui.adsabs.harvard.edu/abs/1998ApJ...507L..59L}
}

@ARTICLE{2010MNRAS.406.2650M,
       author = {{Metzger}, B.~D. and {Mart{\'\i}nez-Pinedo}, G. and {Darbha}, S. and {Quataert}, E. and {Arcones}, A. and {Kasen}, D. and {Thomas}, R. and {Nugent}, P. and {Panov}, I.~V. and {Zinner}, N.~T.},
        title = "{Electromagnetic counterparts of compact object mergers powered by the radioactive decay of r-process nuclei}",
      journal = {\mnras},
         year = 2010,
        month = aug,
       volume = {406},
       number = {4},
        pages = {2650-2662},
          doi = {10.1111/j.1365-2966.2010.16864.x},
archivePrefix = {arXiv},
       eprint = {1001.5029},
 primaryClass = {astro-ph.HE},
       adsurl = {https://ui.adsabs.harvard.edu/abs/2010MNRAS.406.2650M}
}

@ARTICLE{2017ApJ...851L..21V,
       author = {{Villar}, V.~A. and {Guillochon}, J. and {Berger}, E. and {Metzger}, B.~D. and {Cowperthwaite}, P.~S. and {Nicholl}, M. and {Alexander}, K.~D. and {Blanchard}, P.~K. and {Chornock}, R. and {Eftekhari}, T. and {Fong}, W. and {Margutti}, R. and {Williams}, P.~K.~G.},
        title = "{The Combined Ultraviolet, Optical, and Near-infrared Light Curves of the Kilonova Associated with the Binary Neutron Star Merger GW170817: Unified Data Set, Analytic Models, and Physical Implications}",
      journal = {\apjl},
         year = 2017,
        month = dec,
       volume = {851},
       number = {1},
          eid = {L21},
        pages = {L21},
          doi = {10.3847/2041-8213/aa9c84},
archivePrefix = {arXiv},
       eprint = {1710.11576},
 primaryClass = {astro-ph.HE},
       adsurl = {https://ui.adsabs.harvard.edu/abs/2017ApJ...851L..21V}
}

@ARTICLE{1988Natur.333..523R,
       author = {{Rees}, Martin J.},
        title = "{Tidal disruption of stars by black holes of {}10$^{6}$-{}10$^{8}$ solar masses in nearby galaxies}",
      journal = {\nat},
         year = 1988,
        month = jun,
       volume = {333},
       number = {6173},
        pages = {523-528},
          doi = {10.1038/333523a0},
       adsurl = {https://ui.adsabs.harvard.edu/abs/1988Natur.333..523R}
}

@ARTICLE{2011Natur.476..421B,
       author = {{Burrows}, D.~N. and {Kennea}, J.~A. and {Ghisellini}, G. and {Mangano}, V. and {Zhang}, B. and {Page}, K.~L. and {Eracleous}, M. and {Romano}, P. and {Sakamoto}, T. and {Falcone}, A.~D. and {Osborne}, J.~P. and {Campana}, S. and {Beardmore}, A.~P. and {Breeveld}, A.~A. and {Chester}, M.~M. and {Corbet}, R. and {Covino}, S. and {Cummings}, J.~R. and {D'Avanzo}, P. and {D'Elia}, V. and {Esposito}, P. and {Evans}, P.~A. and {Fugazza}, D. and {Gelbord}, J.~M. and {Hiroi}, K. and {Holland}, S.~T. and {Huang}, K.~Y. and {Im}, M. and {Israel}, G. and {Jeon}, Y. and {Jeon}, Y.-B. and {Jun}, H.~D. and {Kawai}, N. and {Kim}, J.~H. and {Krimm}, H.~A. and {Marshall}, F.~E. and {P. M{\'e}sz{\'a}ros} and {Negoro}, H. and {Omodei}, N. and {Park}, W.-K. and {Perkins}, J.~S. and {Sugizaki}, M. and {Sung}, H.-I. and {Tagliaferri}, G. and {Troja}, E. and {Ueda}, Y. and {Urata}, Y. and {Usui}, R. and {Antonelli}, L.~A. and {Barthelmy}, S.~D. and {Cusumano}, G. and {Giommi}, P. and {Melandri}, A. and {Perri}, M. and {Racusin}, J.~L. and {Sbarufatti}, B. and {Siegel}, M.~H. and {Gehrels}, N.},
        title = "{Relativistic jet activity from the tidal disruption of a star by a massive black hole}",
      journal = {\nat},
         year = 2011,
        month = aug,
       volume = {476},
       number = {7361},
        pages = {421-424},
          doi = {10.1038/nature10374},
archivePrefix = {arXiv},
       eprint = {1104.4787},
 primaryClass = {astro-ph.HE},
       adsurl = {https://ui.adsabs.harvard.edu/abs/2011Natur.476..421B}
}

@ARTICLE{2020NewAR..8901538D,
       author = {{De Colle}, Fabio and {Lu}, Wenbin},
        title = "{Jets from Tidal Disruption Events}",
      journal = {\nar},
         year = 2020,
        month = sep,
       volume = {89},
          eid = {101538},
        pages = {101538},
          doi = {10.1016/j.newar.2020.101538},
archivePrefix = {arXiv},
       eprint = {1911.01442},
 primaryClass = {astro-ph.HE},
       adsurl = {https://ui.adsabs.harvard.edu/abs/2020NewAR..8901538D}
}

@ARTICLE{1992ApJ...392L...9D,
       author = {{Duncan}, Robert C. and {Thompson}, Christopher},
        title = "{Formation of Very Strongly Magnetized Neutron Stars: Implications for Gamma-Ray Bursts}",
      journal = {\apjl},
         year = 1992,
        month = jun,
       volume = {392},
        pages = {L9},
          doi = {10.1086/186413},
       adsurl = {https://ui.adsabs.harvard.edu/abs/1992ApJ...392L...9D}
}

@ARTICLE{2008A&ARv..15..225M,
       author = {{Mereghetti}, Sandro},
        title = "{The strongest cosmic magnets: soft gamma-ray repeaters and anomalous X-ray pulsars}",
      journal = {\aapr},
         year = 2008,
        month = jul,
       volume = {15},
       number = {4},
        pages = {225-287},
          doi = {10.1007/s00159-008-0011-z},
archivePrefix = {arXiv},
       eprint = {0804.0250},
 primaryClass = {astro-ph},
       adsurl = {https://ui.adsabs.harvard.edu/abs/2008A&ARv..15..225M}
}

@ARTICLE{1979Natur.282..587M,
       author = {{Mazets}, E.~P. and {Golentskii}, S.~V. and {Ilinskii}, V.~N. and {Aptekar}, R.~L. and {Guryan}, Iu. A.},
        title = "{Observations of a flaring X-ray pulsar in Dorado}",
      journal = {\nat},
         year = 1979,
        month = dec,
       volume = {282},
       number = {5739},
        pages = {587-589},
          doi = {10.1038/282587a0},
       adsurl = {https://ui.adsabs.harvard.edu/abs/1979Natur.282..587M}
}

@ARTICLE{2021Natur.589..211S,
       author = {{Svinkin}, D. and {Frederiks}, D. and {Hurley}, K. and {Aptekar}, R. and {Golenetskii}, S. and {Lysenko}, A. and {Ridnaia}, A.~V. and {Tsvetkova}, A. and {Ulanov}, M. and {Cline}, T.~L. and {Mitrofanov}, I. and {Golovin}, D. and {Kozyrev}, A. and {Litvak}, M. and {Sanin}, A. and {Goldstein}, A. and {Briggs}, M.~S. and {Wilson-Hodge}, C. and {von Kienlin}, A. and {Zhang}, X.-L. and {Rau}, A. and {Savchenko}, V. and {Bozzo}, E. and {Ferrigno}, C. and {Ubertini}, P. and {Bazzano}, A. and {Rodi}, J.~C. and {Barthelmy}, S. and {Cummings}, J. and {Krimm}, H. and {Palmer}, D.~M. and {Boynton}, W. and {Fellows}, C.~W. and {Harshman}, K.~P. and {Enos}, H. and {Starr}, R.},
        title = "{A bright {\ensuremath{\gamma}}-ray flare interpreted as a giant magnetar flare in NGC 253}",
      journal = {\nat},
         year = 2021,
        month = jan,
       volume = {589},
       number = {7841},
        pages = {211-213},
          doi = {10.1038/s41586-020-03076-9},
archivePrefix = {arXiv},
       eprint = {2101.05104},
 primaryClass = {astro-ph.HE},
       adsurl = {https://ui.adsabs.harvard.edu/abs/2021Natur.589..211S}
}

@ARTICLE{2024Natur.629...58M,
       author = {{Mereghetti}, Sandro and {Rigoselli}, Michela and {Salvaterra}, Ruben and {Pacholski}, Dominik Patryk and {Rodi}, James Craig and {Gotz}, Diego and {Arrigoni}, Edoardo and {D'Avanzo}, Paolo and {Adami}, Christophe and {Bazzano}, Angela and {Bozzo}, Enrico and {Brivio}, Riccardo and {Campana}, Sergio and {Cappellaro}, Enrico and {Chenevez}, Jerome and {De Luise}, Fiore and {Ducci}, Lorenzo and {Esposito}, Paolo and {Ferrigno}, Carlo and {Ferro}, Matteo and {Israel}, Gian Luca and {Le Floc'h}, Emeric and {Martin-Carrillo}, Antonio and {Onori}, Francesca and {Rea}, Nanda and {Reguitti}, Andrea and {Savchenko}, Volodymyr and {Souami}, Damya and {Tartaglia}, Leonardo and {Thuillot}, William and {Tiengo}, Andrea and {Tomasella}, Lina and {Topinka}, Martin and {Turpin}, Damien and {Ubertini}, Pietro},
        title = "{A magnetar giant flare in the nearby starburst galaxy M82}",
      journal = {\nat},
         year = 2024,
        month = may,
       volume = {629},
       number = {8010},
        pages = {58-61},
          doi = {10.1038/s41586-024-07285-4},
archivePrefix = {arXiv},
       eprint = {2312.14645},
 primaryClass = {astro-ph.HE},
       adsurl = {https://ui.adsabs.harvard.edu/abs/2024Natur.629...58M}
}

@ARTICLE{2026A&A...710A.139T,
       author = {{Trigg}, Aaron C. and {Burns}, Eric and {Negro}, Michela and {Bala}, Suman and {Bhat}, P.~N. and {Cleveland}, William H. and {Frederiks}, Dmitry D. and {Goldstein}, Adam and {Hristov}, Boyan A. and {Kocevski}, Daniel and {Di Lalla}, Niccol{\`o} and {Lesage}, Stephen and {Mailyan}, Bagrat and {Neights}, Eliza and {Omodei}, Nicola and {Roberts}, Oliver J. and {Scotton}, Lorenzo and {Svinkin}, Dmitry S. and {Wood}, Joshua},
        title = "{From rare events to a population: Discovering overlooked extragalactic magnetar giant flare candidates in archival Fermi Gamma-ray Burst Monitor data}",
      journal = {\aap},
         year = 2026,
        month = jun,
       volume = {710},
          eid = {A139},
        pages = {A139},
          doi = {10.1051/0004-6361/202558217},
archivePrefix = {arXiv},
       eprint = {2510.23367},
 primaryClass = {astro-ph.HE},
       adsurl = {https://ui.adsabs.harvard.edu/abs/2026A&A...710A.139T}
}

@ARTICLE{1993ApJ...413L.101K,
       author = {{Kouveliotou}, Chryssa and {Meegan}, Charles A. and {Fishman}, Gerald J. and {Bhat}, Narayana P. and {Briggs}, Michael S. and {Koshut}, Thomas M. and {Paciesas}, William S. and {Pendleton}, Geoffrey N.},
        title = "{Identification of Two Classes of Gamma-Ray Bursts}",
      journal = {\apjl},
         year = 1993,
        month = aug,
       volume = {413},
        pages = {L101},
          doi = {10.1086/186969},
       adsurl = {https://ui.adsabs.harvard.edu/abs/1993ApJ...413L.101K}
}

@ARTICLE{2026arXiv260726133L,
       author = {{Levan}, Andrew J. and {Rastinejad}, Jillian C. and {Grabham}, Helena-Margaret S. and {Malesani}, Daniele B. and {Tanvir}, Nial R. and {Burns}, Eric and {Gompertz}, Benjamin P. and {Lamb}, Gavin P. and {Chrimes}, Ashley A. and {Jonker}, Peter G. and {Salafia}, Om and {Sarin}, Nikhil and {Mandel}, Ilya and {Martin-Carrillo}, Antonio},
        title = "{Gamma-ray burst progenitors revisited}",
      journal = {arXiv e-prints},
         year = 2026,
        month = jul,
          eid = {arXiv:2607.26133},
        pages = {arXiv:2607.26133},
          doi = {10.48550/arXiv.2607.26133},
archivePrefix = {arXiv},
       eprint = {2607.26133},
 primaryClass = {astro-ph.HE},
       adsurl = {https://ui.adsabs.harvard.edu/abs/2026arXiv260726133L}
}

@ARTICLE{2026arXiv260920787Y,
       author = {{Yang}, Yu-Han and {Troja}, Eleonora and {Monsalves}, Nicolas and {El Kabir}, Massine and {Shahamat Dehsorkh}, Narjes and {Waseem}, Hira},
        title = "{A systematic search for long GRBs without supernovae: global properties and rate of events}",
      journal = {arXiv e-prints},
         year = 2026,
        month = sep,
          eid = {arXiv:2609.20787},
        pages = {arXiv:2609.20787},
          doi = {10.48550/arXiv.2609.20787},
archivePrefix = {arXiv},
       eprint = {2609.20787},
 primaryClass = {astro-ph.HE},
       adsurl = {https://ui.adsabs.harvard.edu/abs/2026arXiv260920787Y}
}

@ARTICLE{2007MNRAS.374L..34K,
       author = {{King}, Andrew and {Olsson}, Emma and {Davies}, Melvyn B.},
        title = "{A new type of long gamma-ray burst}",
      journal = {\mnras},
         year = 2007,
        month = jan,
       volume = {374},
       number = {1},
        pages = {L34-L36},
          doi = {10.1111/j.1745-3933.2006.00259.x},
archivePrefix = {arXiv},
       eprint = {astro-ph/0610452},
 primaryClass = {astro-ph},
       adsurl = {https://ui.adsabs.harvard.edu/abs/2007MNRAS.374L..34K}
}

@ARTICLE{2018A&A...619A..53T,
       author = {{Toonen}, S. and {Perets}, H.~B. and {Igoshev}, A.~P. and {Michaely}, E. and {Zenati}, Y.},
        title = "{The demographics of neutron star - white dwarf mergers. Rates, delay-time distributions, and progenitors}",
      journal = {\aap},
         year = 2018,
        month = nov,
       volume = {619},
          eid = {A53},
        pages = {A53},
          doi = {10.1051/0004-6361/201833164},
archivePrefix = {arXiv},
       eprint = {1804.01538},
 primaryClass = {astro-ph.HE},
       adsurl = {https://ui.adsabs.harvard.edu/abs/2018A&A...619A..53T}
}

@ARTICLE{1999ApJ...520..650F,
       author = {{Fryer}, Chris L. and {Woosley}, S.~E. and {Herant}, Marc and {Davies}, Melvyn B.},
        title = "{Merging White Dwarf/Black Hole Binaries and Gamma-Ray Bursts}",
      journal = {\apj},
         year = 1999,
        month = aug,
       volume = {520},
       number = {2},
        pages = {650-660},
          doi = {10.1086/307467},
archivePrefix = {arXiv},
       eprint = {astro-ph/9808094},
 primaryClass = {astro-ph},
       adsurl = {https://ui.adsabs.harvard.edu/abs/1999ApJ...520..650F}
}

@ARTICLE{2025ApJ...984...77G,
       author = {{Gottlieb}, Ore and {Metzger}, Brian D. and {Foucart}, Francois and {Ramirez-Ruiz}, Enrico},
        title = "{A Unified Model of Kilonovae and Gamma-Ray Bursts in Binary Mergers Establishes Neutron Stars as the Central Engines of Short GRBs}",
      journal = {\apj},
         year = 2025,
        month = may,
       volume = {984},
       number = {1},
          eid = {77},
        pages = {77},
          doi = {10.3847/1538-4357/adc577},
archivePrefix = {arXiv},
       eprint = {2411.13657},
 primaryClass = {astro-ph.HE},
       adsurl = {https://ui.adsabs.harvard.edu/abs/2025ApJ...984...77G}
}

@ARTICLE{2025ApJ...986..185F,
       author = {{Fryer}, Christopher L. and {Burns}, Eric and {Ho}, Anna Y.~Q. and {Corsi}, Alessandra and {Lien}, Amy Y. and {Perley}, Daniel A. and {Vail}, Jada L. and {Villar}, V. Ashley},
        title = "{Explaining Nonmerger Gamma-Ray Bursts and Broad-lined Supernovae with Close Binary Progenitors with Black Hole Central Engines}",
      journal = {\apj},
         year = 2025,
        month = jun,
       volume = {986},
       number = {2},
          eid = {185},
        pages = {185},
          doi = {10.3847/1538-4357/add474},
archivePrefix = {arXiv},
       eprint = {2410.10378},
 primaryClass = {astro-ph.HE},
       adsurl = {https://ui.adsabs.harvard.edu/abs/2025ApJ...986..185F}
}

@ARTICLE{2026arXiv260707819V,
       author = {{Villar}, V. Ashley and {Nugent}, Anya E. and {Burns}, Eric and {Metzger}, Brian D. and {Eftekhari}, Tarraneh and {Klencki}, Jakub and {Fryer}, Christopher L.},
        title = "{Compact Objects Merging with Stars as an Origin of Ultra-Long Gamma-Ray Bursts and Luminous Fast Blue Optical Transients}",
      journal = {arXiv e-prints},
         year = 2026,
        month = jul,
          eid = {arXiv:2607.07819},
        pages = {arXiv:2607.07819},
          doi = {10.48550/arXiv.2607.07819},
archivePrefix = {arXiv},
       eprint = {2607.07819},
 primaryClass = {astro-ph.HE},
       adsurl = {https://ui.adsabs.harvard.edu/abs/2026arXiv260707819V}
}

@ARTICLE{2019A&A...624A.143K,
       author = {{Kann}, D.~A. and {Schady}, P. and {Olivares E.}, F. and {Klose}, S. and {Rossi}, A. and {Perley}, D.~A. and {Kr{\"u}hler}, T. and {Greiner}, J. and {Nicuesa Guelbenzu}, A. and {Elliott}, J. and {Knust}, F. and {Filgas}, R. and {Pian}, E. and {Mazzali}, P. and {Fynbo}, J.~P.~U. and {Leloudas}, G. and {Afonso}, P.~M.~J. and {Delvaux}, C. and {Graham}, J.~F. and {Rau}, A. and {Schmidl}, S. and {Schulze}, S. and {Tanga}, M. and {Updike}, A.~C. and {Varela}, K.},
        title = "{Highly luminous supernovae associated with gamma-ray bursts. I. GRB 111209A/SN 2011kl in the context of stripped-envelope and superluminous supernovae}",
      journal = {\aap},
         year = 2019,
        month = apr,
       volume = {624},
          eid = {A143},
        pages = {A143},
          doi = {10.1051/0004-6361/201629162},
archivePrefix = {arXiv},
       eprint = {1606.06791},
 primaryClass = {astro-ph.HE},
       adsurl = {https://ui.adsabs.harvard.edu/abs/2019A&A...624A.143K}
}

@ARTICLE{2022ApJ...932...84M,
       author = {{Metzger}, Brian D.},
        title = "{Luminous Fast Blue Optical Transients and Type Ibn/Icn SNe from Wolf-Rayet/Black Hole Mergers}",
      journal = {\apj},
         year = 2022,
        month = jun,
       volume = {932},
       number = {2},
          eid = {84},
        pages = {84},
          doi = {10.3847/1538-4357/ac6d59},
archivePrefix = {arXiv},
       eprint = {2203.04331},
 primaryClass = {astro-ph.HE},
       adsurl = {https://ui.adsabs.harvard.edu/abs/2022ApJ...932...84M}
}

@ARTICLE{2025ApJ...982L..47V,
       author = {{van Dalen}, Joyce N.~D. and {Levan}, Andrew J. and {Jonker}, Peter G. and {Malesani}, Daniele Bj{\o}rn and {Izzo}, Luca and {Sarin}, Nikhil and {Quirola-V{\'a}squez}, Jonathan and {Mata S{\'a}nchez}, Daniel and {de Ugarte Postigo}, Antonio and {van Hoof}, Agnes P.~C. and {Torres}, Manuel A.~P. and {Schulze}, Steve and {Littlefair}, Stuart P. and {Chrimes}, Ashley and {Ravasio}, Maria E. and {Bauer}, Franz E. and {Martin-Carrillo}, Antonio and {Fraser}, Morgan and {van der Horst}, Alexander J. and {Jakobsson}, Pall and {O'Brien}, Paul and {De Pasquale}, Massimiliano and {Pugliese}, Giovanna and {Sollerman}, Jesper and {Tanvir}, Nial R. and {Zafar}, Tayyaba and {Anderson}, Joseph P. and {Galbany}, Llu{\'\i}s and {Gal-Yam}, Avishay and {Gromadzki}, Mariusz and {M{\"u}ller-Bravo}, Tom{\'a}s E. and {Ragosta}, Fabio and {Terwel}, Jacco H.},
        title = "{The Einstein Probe Transient EP240414a: Linking Fast X-Ray Transients, Gamma-Ray Bursts, and Luminous Fast Blue Optical Transients}",
      journal = {\apjl},
         year = 2025,
        month = apr,
       volume = {982},
       number = {2},
          eid = {L47},
        pages = {L47},
          doi = {10.3847/2041-8213/adbc7e},
archivePrefix = {arXiv},
       eprint = {2409.19056},
 primaryClass = {astro-ph.HE},
       adsurl = {https://ui.adsabs.harvard.edu/abs/2025ApJ...982L..47V}
}

@ARTICLE{1998ApJ...502L...9F,
       author = {{Fryer}, C.~L. and {Woosley}, S.~E.},
        title = "{Helium Star/Black Hole Mergers: A New Gamma-Ray Burst Model}",
      journal = {\apjl},
         year = 1998,
        month = jul,
       volume = {502},
       number = {1},
        pages = {L9-L12},
          doi = {10.1086/311493},
archivePrefix = {arXiv},
       eprint = {astro-ph/9804167},
 primaryClass = {astro-ph},
       adsurl = {https://ui.adsabs.harvard.edu/abs/1998ApJ...502L...9F}
}

@ARTICLE{2026MNRAS.545f2019N,
       author = {{Neights}, Eliza and {Burns}, Eric and {Fryer}, Chris L. and {Svinkin}, Dmitry and {Bala}, Suman and {Hamburg}, Rachel and {Gill}, Ramandeep and {Negro}, Michela and {Masterson}, Megan and {DeLaunay}, James and {Lawrence}, David J. and {Abrahams}, Sophie E.~D. and {Kawakubo}, Yuta and {Beniamini}, Paz and {Diget}, Christian Aa and {Frederiks}, Dmitry and {Goldsten}, John and {Goldstein}, Adam and {Hall-Smith}, Alexander D. and {Kara}, Erin and {Laird}, Alison M. and {Lamb}, Gavin P. and {Roberts}, Oliver J. and {Seeb}, Ryan and {Villar}, V. Ashley and {Airasca}, Aldana Holzmann and {Barber}, Joseph R. and {Bhat}, P. Narayana and {Bissaldi}, Elisabetta and {Briggs}, Michael S. and {Cleveland}, William H. and {Dalessi}, Sarah and {Depalo}, Davide and {Giles}, Misty M. and {Granot}, Jonathan and {Hristov}, Boyan A. and {Hui}, C. Michelle and {von Kienlin}, Andreas and {Kierans}, Carolyn and {Kocevski}, Daniel and {Lesage}, Stephen and {Lysenko}, Alexandra L. and {Mailyan}, Bagrat and {Malacaria}, Christian and {Mukherjee}, Oindabi and {Parsotan}, Tyler and {Ridnaia}, Anna and {Ronchini}, Samuele and {Scotton}, Lorenzo and {Trigg}, Aaron C. and {Tsvetkova}, Anastasia and {Ulanov}, Mikhail and {Veres}, P{\'e}ter and {Williams}, Maia and {Wilson-Hodge}, Colleen A. and {Wood}, Joshua},
        title = "{GRB 250702B: discovery of a gamma-ray burst from a black hole falling into a star}",
      journal = {\mnras},
         year = 2026,
        month = jan,
       volume = {545},
       number = {2},
          eid = {staf2019},
        pages = {staf2019},
          doi = {10.1093/mnras/staf2019},
archivePrefix = {arXiv},
       eprint = {2509.22792},
 primaryClass = {astro-ph.HE},
       adsurl = {https://ui.adsabs.harvard.edu/abs/2026MNRAS.545f2019N}
}

@ARTICLE{2011ApJ...743..134K,
       author = {{Krolik}, Julian H. and {Piran}, Tsvi},
        title = "{Swift J1644+57: A White Dwarf Tidally Disrupted by a {}10$^{4}$ M $_{☉}$ Black Hole?}",
      journal = {\apj},
         year = 2011,
        month = dec,
       volume = {743},
       number = {2},
          eid = {134},
        pages = {134},
          doi = {10.1088/0004-637X/743/2/134},
archivePrefix = {arXiv},
       eprint = {1106.0923},
 primaryClass = {astro-ph.HE},
       adsurl = {https://ui.adsabs.harvard.edu/abs/2011ApJ...743..134K}
}

@ARTICLE{2014ApJ...794....9M,
       author = {{MacLeod}, Morgan and {Goldstein}, Jacqueline and {Ramirez-Ruiz}, Enrico and {Guillochon}, James and {Samsing}, Johan},
        title = "{Illuminating Massive Black Holes with White Dwarfs: Orbital Dynamics and High-energy Transients from Tidal Interactions}",
      journal = {\apj},
         year = 2014,
        month = oct,
       volume = {794},
       number = {1},
          eid = {9},
        pages = {9},
          doi = {10.1088/0004-637X/794/1/9},
archivePrefix = {arXiv},
       eprint = {1405.1426},
 primaryClass = {astro-ph.HE},
       adsurl = {https://ui.adsabs.harvard.edu/abs/2014ApJ...794....9M}
}

@ARTICLE{2016ApJ...833..110I,
       author = {{Ioka}, Kunihito and {Hotokezaka}, Kenta and {Piran}, Tsvi},
        title = "{Are Ultra-long Gamma-Ray Bursts Caused by Blue Supergiant Collapsars, Newborn Magnetars, or White Dwarf Tidal Disruption Events?}",
      journal = {\apj},
         year = 2016,
        month = dec,
       volume = {833},
       number = {1},
          eid = {110},
        pages = {110},
          doi = {10.3847/1538-4357/833/1/110},
archivePrefix = {arXiv},
       eprint = {1608.02938},
 primaryClass = {astro-ph.HE},
       adsurl = {https://ui.adsabs.harvard.edu/abs/2016ApJ...833..110I}
}

@article{frederiks2019grb,
  title={GRB observations with Konus-WIND experiment},
  author={Frederiks, D and Svinkin, D and Tsvetkova, A and Aptekar, R and Golenetskii, S and Kozlova, A and Lysenko, A and Ulanov, M},
  journal={arXiv preprint arXiv:1907.00402},
  year={2019}
}

@ARTICLE{2026arXiv260223299Y,
       author = {{Yuan}, Chengchao and {Jiang}, Ning and {Dai}, Zi-Gao},
        title = "{A White Dwarf Tidal Disruption by an Intermediate-Mass Black Hole as the Progenitor of Ultra-long GRB 250702B}",
      journal = {arXiv e-prints},
         year = 2026,
        month = feb,
          eid = {arXiv:2602.23299},
        pages = {arXiv:2602.23299},
          doi = {10.48550/arXiv.2602.23299},
archivePrefix = {arXiv},
       eprint = {2602.23299},
 primaryClass = {astro-ph.HE},
       adsurl = {https://ui.adsabs.harvard.edu/abs/2026arXiv260223299Y}
}

@ARTICLE{2007ApJ...662.1111L,
       author = {{Liang}, Enwei and {Zhang}, Bing and {Virgili}, Francisco and {Dai}, Z.~G.},
        title = "{Low-Luminosity Gamma-Ray Bursts as a Unique Population: Luminosity Function, Local Rate, and Beaming Factor}",
      journal = {\apj},
         year = 2007,
        month = jun,
       volume = {662},
       number = {2},
        pages = {1111-1118},
          doi = {10.1086/517959},
archivePrefix = {arXiv},
       eprint = {astro-ph/0605200},
 primaryClass = {astro-ph},
       adsurl = {https://ui.adsabs.harvard.edu/abs/2007ApJ...662.1111L}
}

@ARTICLE{2015ApJ...812...33S,
       author = {{Sun}, Hui and {Zhang}, Bing and {Li}, Zhuo},
        title = "{Extragalactic High-energy Transients: Event Rate Densities and Luminosity Functions}",
      journal = {\apj},
         year = 2015,
        month = oct,
       volume = {812},
       number = {1},
          eid = {33},
        pages = {33},
          doi = {10.1088/0004-637X/812/1/33},
archivePrefix = {arXiv},
       eprint = {1509.01592},
 primaryClass = {astro-ph.HE},
       adsurl = {https://ui.adsabs.harvard.edu/abs/2015ApJ...812...33S}
}

@ARTICLE{2018ApJ...863L..34B,
       author = {{Burns}, E. and {Veres}, P. and {Connaughton}, V. and {Racusin}, J. and {Briggs}, M.~S. and {Christensen}, N. and {Goldstein}, A. and {Hamburg}, R. and {Kocevski}, D. and {McEnery}, J. and {Bissaldi}, E. and {Dal Canton}, T. and {Cleveland}, W.~H. and {Gibby}, M.~H. and {Hui}, C.~M. and {von Kienlin}, A. and {Mailyan}, B. and {Paciesas}, W.~S. and {Roberts}, O.~J. and {Siellez}, K. and {Stanbro}, M. and {Wilson-Hodge}, C.~A.},
        title = "{Fermi GBM Observations of GRB 150101B: A Second Nearby Event with a Short Hard Spike and a Soft Tail}",
      journal = {\apjl},
         year = 2018,
        month = aug,
       volume = {863},
       number = {2},
          eid = {L34},
        pages = {L34},
          doi = {10.3847/2041-8213/aad813},
archivePrefix = {arXiv},
       eprint = {1807.02866},
 primaryClass = {astro-ph.HE},
       adsurl = {https://ui.adsabs.harvard.edu/abs/2018ApJ...863L..34B}
}

@ARTICLE{2023A&A...680A..45S,
       author = {{Salafia}, Om Sharan and {Ravasio}, Maria Edvige and {Ghirlanda}, Giancarlo and {Mandel}, Ilya},
        title = "{The short gamma-ray burst population in a quasi-universal jet scenario}",
      journal = {\aap},
         year = 2023,
        month = dec,
       volume = {680},
          eid = {A45},
        pages = {A45},
          doi = {10.1051/0004-6361/202347298},
archivePrefix = {arXiv},
       eprint = {2306.15488},
 primaryClass = {astro-ph.HE},
       adsurl = {https://ui.adsabs.harvard.edu/abs/2023A&A...680A..45S}
}

@ARTICLE{2025MNRAS.544.3158H,
       author = {{Howell}, E.~J. and {Burns}, E. and {Goldstein}, A.},
        title = "{The apparent and cosmic event rate densities of short gamma-ray bursts}",
      journal = {\mnras},
         year = 2025,
        month = dec,
       volume = {544},
       number = {4},
        pages = {3158-3172},
          doi = {10.1093/mnras/staf1915},
archivePrefix = {arXiv},
       eprint = {2411.17244},
 primaryClass = {astro-ph.HE},
       adsurl = {https://ui.adsabs.harvard.edu/abs/2025MNRAS.544.3158H}
}

@ARTICLE{1997ApJ...487L...1R,
       author = {{Rhoads}, James E.},
        title = "{How to Tell a Jet from a Balloon: A Proposed Test for Beaming in Gamma-Ray Bursts}",
      journal = {\apjl},
         year = 1997,
        month = sep,
       volume = {487},
       number = {1},
        pages = {L1-L4},
          doi = {10.1086/310876},
archivePrefix = {arXiv},
       eprint = {astro-ph/9705163},
 primaryClass = {astro-ph},
       adsurl = {https://ui.adsabs.harvard.edu/abs/1997ApJ...487L...1R}
}

@ARTICLE{2015MNRAS.450.3549S,
       author = {{Salafia}, O.~S. and {Ghisellini}, G. and {Pescalli}, A. and {Ghirlanda}, G. and {Nappo}, F.},
        title = "{Structure of gamma-ray burst jets: intrinsic versus apparent properties}",
      journal = {\mnras},
         year = 2015,
        month = jul,
       volume = {450},
       number = {4},
        pages = {3549-3558},
          doi = {10.1093/mnras/stv766},
archivePrefix = {arXiv},
       eprint = {1502.06608},
 primaryClass = {astro-ph.HE},
       adsurl = {https://ui.adsabs.harvard.edu/abs/2015MNRAS.450.3549S}
}

@ARTICLE{2019MNRAS.485.1435H,
       author = {{Howell}, E.~J. and {Ackley}, K. and {Rowlinson}, A. and {Coward}, D.},
        title = "{Joint gravitational wave - gamma-ray burst detection rates in the aftermath of GW170817}",
      journal = {\mnras},
         year = 2019,
        month = may,
       volume = {485},
       number = {1},
        pages = {1435-1447},
          doi = {10.1093/mnras/stz455},
archivePrefix = {arXiv},
       eprint = {1811.09168},
 primaryClass = {astro-ph.HE},
       adsurl = {https://ui.adsabs.harvard.edu/abs/2019MNRAS.485.1435H}
}

@ARTICLE{2011ApJ...739L..55B,
       author = {{Bromberg}, Omer and {Nakar}, Ehud and {Piran}, Tsvi},
        title = "{Are Low-luminosity Gamma-Ray Bursts Generated by Relativistic Jets?}",
      journal = {\apjl},
         year = 2011,
        month = oct,
       volume = {739},
       number = {2},
          eid = {L55},
        pages = {L55},
          doi = {10.1088/2041-8205/739/2/L55},
archivePrefix = {arXiv},
       eprint = {1107.1346},
 primaryClass = {astro-ph.HE},
       adsurl = {https://ui.adsabs.harvard.edu/abs/2011ApJ...739L..55B}
}

@ARTICLE{1998Natur.395..663K,
       author = {{Kulkarni}, S.~R. and {Frail}, D.~A. and {Wieringa}, M.~H. and {Ekers}, R.~D. and {Sadler}, E.~M. and {Wark}, R.~M. and {Higdon}, J.~L. and {Phinney}, E.~S. and {Bloom}, J.~S.},
        title = "{Radio emission from the unusual supernova 1998bw and its association with the {\ensuremath{\gamma}}-ray burst of 25 April 1998}",
      journal = {\nat},
         year = 1998,
        month = oct,
       volume = {395},
       number = {6703},
        pages = {663-669},
          doi = {10.1038/27139},
       adsurl = {https://ui.adsabs.harvard.edu/abs/1998Natur.395..663K}
}

@ARTICLE{2006Natur.442.1008C,
       author = {{Campana}, S. and {Mangano}, V. and {Blustin}, A.~J. and {Brown}, P. and {Burrows}, D.~N. and {Chincarini}, G. and {Cummings}, J.~R. and {Cusumano}, G. and {Della Valle}, M. and {Malesani}, D. and {M{\'e}sz{\'a}ros}, P. and {Nousek}, J.~A. and {Page}, M. and {Sakamoto}, T. and {Waxman}, E. and {Zhang}, B. and {Dai}, Z.~G. and {Gehrels}, N. and {Immler}, S. and {Marshall}, F.~E. and {Mason}, K.~O. and {Moretti}, A. and {O'Brien}, P.~T. and {Osborne}, J.~P. and {Page}, K.~L. and {Romano}, P. and {Roming}, P.~W.~A. and {Tagliaferri}, G. and {Cominsky}, L.~R. and {Giommi}, P. and {Godet}, O. and {Kennea}, J.~A. and {Krimm}, H. and {Angelini}, L. and {Barthelmy}, S.~D. and {Boyd}, P.~T. and {Palmer}, D.~M. and {Wells}, A.~A. and {White}, N.~E.},
        title = "{The association of GRB 060218 with a supernova and the evolution of the shock wave}",
      journal = {\nat},
         year = 2006,
        month = aug,
       volume = {442},
       number = {7106},
        pages = {1008-1010},
          doi = {10.1038/nature04892},
archivePrefix = {arXiv},
       eprint = {astro-ph/0603279},
 primaryClass = {astro-ph},
       adsurl = {https://ui.adsabs.harvard.edu/abs/2006Natur.442.1008C}
}

@INPROCEEDINGS{2001grba.conf...16H,
       author = {{Heise}, John and {Zand}, Jean In't. and {Kippen}, R. Marc and {Woods}, Peter M.},
        title = "{X-Ray Flashes and X-Ray Rich Gamma Ray Bursts}",
    booktitle = {Gamma-ray Bursts in the Afterglow Era},
         year = 2001,
       editor = {{Costa}, Enrico and {Frontera}, Filippo and {Hjorth}, Jens},
        month = jan,
        pages = {16},
          doi = {10.1007/10853853_4},
       adsurl = {https://ui.adsabs.harvard.edu/abs/2001grba.conf...16H}
}

@ARTICLE{2005ApJ...629..311S,
       author = {{Sakamoto}, T. and {Lamb}, D.~Q. and {Kawai}, N. and {Yoshida}, A. and {Graziani}, C. and {Fenimore}, E.~E. and {Donaghy}, T.~Q. and {Matsuoka}, M. and {Suzuki}, M. and {Ricker}, G. and {Atteia}, J.-L. and {Shirasaki}, Y. and {Tamagawa}, T. and {Torii}, K. and {Galassi}, M. and {Doty}, J. and {Vanderspek}, R. and {Crew}, G.~B. and {Villasenor}, J. and {Butler}, N. and {Prigozhin}, G. and {Jernigan}, J.~G. and {Barraud}, C. and {Boer}, M. and {Dezalay}, J.-P. and {Olive}, J.-F. and {Hurley}, K. and {Levine}, A. and {Monnelly}, G. and {Martel}, F. and {Morgan}, E. and {Woosley}, S.~E. and {Cline}, T. and {Braga}, J. and {Manchanda}, R. and {Pizzichini}, G. and {Takagishi}, K. and {Yamauchi}, M.},
        title = "{Global Characteristics of X-Ray Flashes and X-Ray-Rich Gamma-Ray Bursts Observed by HETE-2}",
      journal = {\apj},
         year = 2005,
        month = aug,
       volume = {629},
       number = {1},
        pages = {311-327},
          doi = {10.1086/431235},
       adsurl = {https://ui.adsabs.harvard.edu/abs/2005ApJ...629..311S}
}

@ARTICLE{2008ApJ...679..570S,
       author = {{Sakamoto}, T. and {Hullinger}, D. and {Sato}, G. and {Yamazaki}, R. and {Barbier}, L. and {Barthelmy}, S.~D. and {Cummings}, J.~R. and {Fenimore}, E.~E. and {Gehrels}, N. and {Krimm}, H.~A. and {Lamb}, D.~Q. and {Markwardt}, C.~B. and {Osborne}, J.~P. and {Palmer}, D.~M. and {Parsons}, A.~M. and {Stamatikos}, M. and {Tueller}, J.},
        title = "{Global Properties of X-Ray Flashes and X-Ray-Rich Gamma-Ray Bursts Observed by Swift}",
      journal = {\apj},
         year = 2008,
        month = may,
       volume = {679},
       number = {1},
        pages = {570-586},
          doi = {10.1086/586884},
archivePrefix = {arXiv},
       eprint = {0801.4319},
 primaryClass = {astro-ph},
       adsurl = {https://ui.adsabs.harvard.edu/abs/2008ApJ...679..570S}
}

@ARTICLE{1999ApJ...513..656D,
       author = {{Dermer}, Charles D. and {Chiang}, James and {B{\"o}ttcher}, Markus},
        title = "{Fireball Loading and the Blast-Wave Model of Gamma-Ray Bursts}",
      journal = {\apj},
         year = 1999,
        month = mar,
       volume = {513},
       number = {2},
        pages = {656-668},
          doi = {10.1086/306871},
archivePrefix = {arXiv},
       eprint = {astro-ph/9804174},
 primaryClass = {astro-ph},
       adsurl = {https://ui.adsabs.harvard.edu/abs/1999ApJ...513..656D}
}

@ARTICLE{2025ApJ...986L...4H,
       author = {{Hamidani}, Hamid and {Sato}, Yuri and {Kashiyama}, Kazumi and {Tanaka}, Masaomi and {Ioka}, Kunihito and {Kimura}, Shigeo S.},
        title = "{EP240414a: A Gamma-Ray Burst Jet Weakened by an Extended Circumstellar Material}",
      journal = {\apjl},
         year = 2025,
        month = jun,
       volume = {986},
       number = {1},
          eid = {L4},
        pages = {L4},
          doi = {10.3847/2041-8213/add99d},
archivePrefix = {arXiv},
       eprint = {2503.16243},
 primaryClass = {astro-ph.HE},
       adsurl = {https://ui.adsabs.harvard.edu/abs/2025ApJ...986L...4H}
}

@ARTICLE{2026arXiv260527226T,
       author = {{The LIGO Scientific Collaboration} and {the Virgo Collaboration} and {the KAGRA Collaboration} and {Abac}, A.~G. and {Abe}, A. and {Abouelfettouh}, I. and {Acernese}, F. and {Ackley}, K. and {Adam}, A. and {Adhicary}, S. and et al.},
        title = "{GWTC-5.0: Population Properties of Merging Compact Binaries}",
      journal = {arXiv e-prints},
         year = 2026,
        month = may,
          eid = {arXiv:2605.27226},
        pages = {arXiv:2605.27226},
          doi = {10.48550/arXiv.2605.27226},
archivePrefix = {arXiv},
       eprint = {2605.27226},
 primaryClass = {astro-ph.HE},
       adsurl = {https://scixplorer.org/abs/2026arXiv260527226T}
}

@ARTICLE{2025ApJ...993L..37O,
       author = {{O'Connor}, Brendan and {Beniamini}, Paz and {Troja}, Eleonora and {Busmann}, Malte and {Dichiara}, Simone and {Gill}, Ramandeep and {Granot}, Jonathan and {Moss}, Michael J. and {Hall}, Xander J. and {Palmese}, Antonella and et al.},
        title = "{The Redshift Distribution of Einstein Probe Transients Supports Their Relation to Gamma-Ray Bursts}",
      journal = {\apjl},
         year = 2025,
        month = nov,
       volume = {993},
       number = {1},
          eid = {L37},
        pages = {L37},
          doi = {10.3847/2041-8213/ae146b},
archivePrefix = {arXiv},
       eprint = {2509.07141},
 primaryClass = {astro-ph.HE},
       adsurl = {https://scixplorer.org/abs/2025ApJ...993L..37O}
}

@ARTICLE{2022ApJ...931L..23L,
       author = {{L{\"u}}, Hou-Jun and {Yuan}, Hao-Yu and {Yi}, Ting-Feng and {Wang}, Xiang-Gao and {Hu}, You-Dong and {Yuan}, Yong and {Rice}, Jared and {Wang}, Jian-Guo and {Cao}, Jia-Xin and {Kong}, De-Feng and et al.},
        title = "{GRB 211227A as a Peculiar Long Gamma-Ray Burst from a Compact Star Merger}",
      journal = {\apjl},
         year = 2022,
        month = jun,
       volume = {931},
       number = {2},
          eid = {L23},
        pages = {L23},
          doi = {10.3847/2041-8213/ac6e3a},
archivePrefix = {arXiv},
       eprint = {2201.06395},
 primaryClass = {astro-ph.HE},
       adsurl = {https://scixplorer.org/abs/2022ApJ...931L..23L}
}

@ARTICLE{2024MNRAS.535.2800L,
       author = {{Lloyd-Ronning}, Nicole M. and {Johnson}, Jarrett and {Upton Sanderbeck}, Phoebe and {Silva}, Makana and {Cheng}, Roseanne M.},
        title = "{White dwarf-black hole binary progenitors of low-redshift gamma-ray bursts}",
      journal = {\mnras},
         year = 2024,
        month = dec,
       volume = {535},
       number = {3},
        pages = {2800-2811},
          doi = {10.1093/mnras/stae2502},
archivePrefix = {arXiv},
       eprint = {2408.12654},
 primaryClass = {astro-ph.HE},
       adsurl = {https://scixplorer.org/abs/2024MNRAS.535.2800L}
}

@ARTICLE{2026ApJ..1006L..36S,
       author = {{Srinivasaragavan}, Gokul P. and {Li}, Dongyue and {Hall}, Xander J. and {Gottlieb}, Ore and {Schroeder}, Genevieve and {Liu}, Heyang and {O'Connor}, Brendan and {Jin}, Chichuan and {Kasliwal}, Mansi and {Ahumada}, Tom{\'a}s and {Wu}, Qinyu and {Fryer}, Christopher L. and {Niblett}, Annabelle E. and {Xu}, Dong and {Ravasio}, Maria Edvige and {Daja}, Grace and {Li}, Wenxiong and {Anand}, Shreya and {Ho}, Anna Y.~Q. and {Sun}, Hui and {Perley}, Daniel A. and {Yan}, Lin and {Burns}, Eric and {Cenko}, S. Bradley and {Sollerman}, Jesper and {Sarin}, Nikhil and {Piro}, Anthony L. and {Aryan}, Amar and {Miller}, M. Coleman and {An}, Jie and {An}, Tao and {Andrews}, Moira and {Augustin}, Jule and {Bellm}, Eric C. and {Bochenek}, Aleksandra and {Busmann}, Malte and {Chanchaiworawit}, Krittapas and {Cheng}, Huaqing and {Caballero-Garc{\'\i}a}, Maria D. and {Castro-Tirado}, Alberto J. and {Esamdin}, Ali and {Fab{\'a}-Moreno}, Jennifer and {Farah}, Joseph and {Fern{\'a}ndez-Garc{\'\i}a}, Emilio and {Fu}, Shaoyu and {Fynbo}, Johan P.~U. and {Gassert}, Julius and {Padilla Gonzalez}, Estefania and {P{\'e}rez-Garc{\'\i}a}, Ignacio and {Graham}, Matthew and {Gritsevich}, Maria and {Gruen}, Daniel and {Guziy}, Sergiy and {He}, Linbo and {Howell}, D. Andrew and {Hu}, Jingwei and {Hu}, You-Dong and {Iskandar}, Abdusamatjan and {Jaimes}, Joahan Castaneda and {Jiang}, Ji-An and {Jiang}, Ning and {Jiang}, Shuaiqing and {Liang}, Runduo and {Ling}, Zhixing and {Liu}, Jialian and {Liu}, Xing and {Liu}, Yuan and {Masci}, Frank J. and {McCully}, Curtis and {Newsome}, Megan and {Noysena}, Kanthanakorn and {Pandey}, Shashi B. and {Ni}, Kangrui and {Palmese}, Antonella and {Peng}, Han-Long and {Purdum}, Josiah and {Qin}, Yu-Jing and {Rose}, Sam and {Rusholme}, Ben and {S{\'a}nchez-Ram{\'\i}rez}, Rub{\'e}n and {Sevilla}, Cassie and {Smith}, Roger and {Song}, Yujia and {Sravan}, Niharika and {Stein}, Robert and {Tabor}, Constantin and {Terreran}, Giacomo and {Tinyanont}, Samaporn and {Vega}, Pablo and {Wang}, Letian and {Waing}, Tinggui and {Wang}, Xiaofeng and {Wu}, Siyu and {Wu}, Xuefeng and {Wynn}, Kathryn and {Xu}, Yunfei and {Yan}, Shengyu and {Yuan}, Weimin and {Zhang}, Binbin and {Zhang}, Chen and {Zhu}, Zipei and {Zuo}, Xiaoxiong and {Bhullar}, Gursimran},
        title = "{EP250827b/SN 2025wkm: An X-Ray Flash-supernova Powered by a Central Engine and Circumstellar Interaction}",
      journal = {\apjl},
         year = 2026,
        month = aug,
       volume = {1006},
       number = {2},
          eid = {L36},
        pages = {L36},
          doi = {10.3847/2041-8213/ae7a68},
archivePrefix = {arXiv},
       eprint = {2512.10239},
 primaryClass = {astro-ph.HE},
       adsurl = {https://ui.adsabs.harvard.edu/abs/2026ApJ..1006L..36S}
}

@ARTICLE{2026ApJ..1007L...9R,
       author = {{Rastinejad}, Jillian C. and {Srinivasaragavan}, Gokul and {Sarin}, Nikhil and {O'Dwyer}, Tanner and {Cenko}, S. Bradley and {Leung}, James K. and {Nugent}, Anya E. and {Perley}, Daniel A. and {Schroeder}, Genevieve and {Anand}, Shreya and {Ahumada}, Tom{\'a}s and {Andreoni}, Igor and {Bochenek}, Aleksandra and {Corsi}, Alessandra and {Fremling}, Christoffer and {Ho}, Anna Y.~Q. and {Kasliwal}, Mansi M. and {Mo}, Geoffrey and {Salgundi}, Anirudh and {Sippy}, Kendall I. and {Sollerman}, J. and {Bellm}, Eric C. and {Chen}, Tracy X. and {Coughlin}, Michael W. and {Davis}, Michael C. and {De Colle}, Fabio and {Frostig}, Danielle and {Fryer}, Christopher L. and {Graham}, Michael J. and {Hall}, Xander J. and {Hinds}, K.-R. and {Izzo}, Luca and {Jacobson-Gal{\'a}n}, Wynn and {Lourie}, Nathan P. and {Maeda}, Keiichi and {Purdum}, Josiah and {Rusholme}, Ben and {Singh}, Avinash and {Stein}, Robert},
        title = "{A Multiwavelength View of the First Type Ic-BL Supernova with an Einstein Probe X-Ray Shock Breakout}",
      journal = {\apjl},
         year = 2026,
        month = aug,
       volume = {1007},
       number = {1},
          eid = {L9},
        pages = {L9},
          doi = {10.3847/2041-8213/ae8a4b},
       adsurl = {https://ui.adsabs.harvard.edu/abs/2026ApJ..1007L...9R}
}

@ARTICLE{2020ApJ...904...35P,
       author = {{Perley}, Daniel A. and {Fremling}, Christoffer and {Sollerman}, Jesper and {Miller}, Adam A. and {Dahiwale}, Aishwarya S. and {Sharma}, Yashvi and {Bellm}, Eric C. and {Biswas}, Rahul and {Brink}, Thomas G. and {Bruch}, Rachel J. and {De}, Kishalay and {Dekany}, Richard and {Drake}, Andrew J. and {Duev}, Dmitry A. and {Filippenko}, Alexei V. and {Gal-Yam}, Avishay and {Goobar}, Ariel and {Graham}, Matthew J. and {Graham}, Melissa L. and {Ho}, Anna Y.~Q. and {Irani}, Ido and {Kasliwal}, Mansi M. and {Kim}, Young-Lo and {Kulkarni}, S.~R. and {Mahabal}, Ashish and {Masci}, Frank J. and {Modak}, Shaunak and {Neill}, James D. and {Nordin}, Jakob and {Riddle}, Reed L. and {Soumagnac}, Maayane T. and {Strotjohann}, Nora L. and {Schulze}, Steve and {Taggart}, Kirsty and {Tzanidakis}, Anastasios and {Walters}, Richard S. and {Yan}, Lin},
        title = "{The Zwicky Transient Facility Bright Transient Survey. II. A Public Statistical Sample for Exploring Supernova Demographics}",
      journal = {\apj},
         year = 2020,
        month = nov,
       volume = {904},
       number = {1},
          eid = {35},
        pages = {35},
          doi = {10.3847/1538-4357/abbd98},
archivePrefix = {arXiv},
       eprint = {2009.01242},
 primaryClass = {astro-ph.HE},
       adsurl = {https://ui.adsabs.harvard.edu/abs/2020ApJ...904...35P}
}

@ARTICLE{2023ApJ...953..179C,
       author = {{Corsi}, Alessandra and {Ho}, Anna Y.~Q. and {Cenko}, S. Bradley and {Kulkarni}, Shrinivas R. and {Anand}, Shreya and {Yang}, Sheng and {Sollerman}, Jesper and {Srinivasaragavan}, Gokul P. and {Omand}, Conor M.~B. and {Balasubramanian}, Arvind and {Frail}, Dale A. and {Fremling}, Christoffer and {Perley}, Daniel A. and {Yao}, Yuhan and {Dahiwale}, Aishwarya S. and {De}, Kishalay and {Dugas}, Alison and {Hankins}, Matthew and {Jencson}, Jacob and {Kasliwal}, Mansi M. and {Tzanidakis}, Anastasios and {Bellm}, Eric C. and {Laher}, Russ R. and {Masci}, Frank J. and {Purdum}, Josiah N. and {Regnault}, Nicolas},
        title = "{A Search for Relativistic Ejecta in a Sample of ZTF Broad-lined Type Ic Supernovae}",
      journal = {\apj},
         year = 2023,
        month = aug,
       volume = {953},
       number = {2},
          eid = {179},
        pages = {179},
          doi = {10.3847/1538-4357/acd3f2},
archivePrefix = {arXiv},
       eprint = {2210.09536},
 primaryClass = {astro-ph.HE},
       adsurl = {https://ui.adsabs.harvard.edu/abs/2023ApJ...953..179C}
}

@ARTICLE{2026ApJ..1002..194O,
       author = {{O'Dwyer}, Tanner and {Corsi}, Alessandra and {Yang}, Sheng and {Anand}, Shreya and {Cenko}, S. Bradley and {Srinivasaragavan}, Gokul P. and {Ho}, Anna Y.~Q. and {Sollerman}, Jesper and {Zhou}, Bei and {Balasubramanian}, Arvind and {Chang}, Po-Wen and {Kamionkowski}, Marc and {Perley}, Daniel and {Laher}, Russ R. and {Murase}, Kohta and {Masci}, Frank J. and {Kasliwal}, Mansi M. and {Purdum}, Josiah N. and {Graham}, Matthew J.},
        title = "{A Search for Successful and Choked Jets in Nearby Broad-lined Type Ic Supernovae}",
      journal = {\apj},
         year = 2026,
        month = may,
       volume = {1002},
       number = {2},
          eid = {194},
        pages = {194},
          doi = {10.3847/1538-4357/ae522d},
archivePrefix = {arXiv},
       eprint = {2512.08822},
 primaryClass = {astro-ph.HE},
       adsurl = {https://ui.adsabs.harvard.edu/abs/2026ApJ..1002..194O}
}

@ARTICLE{2020ApJ...892..153M,
       author = {{Modjaz}, Maryam and {Bianco}, Federica B. and {Siwek}, Magdalena and {Huang}, Shan and {Perley}, Daniel A. and {Fierroz}, David and {Liu}, Yu-Qian and {Arcavi}, Iair and {Gal-Yam}, Avishay and {Filippenko}, Alexei V. and {Blagorodnova}, Nadia and {Cenko}, Bradley S. and {Kasliwal}, Mansi and {Kulkarni}, Shri and {Schulze}, Steve and {Taggart}, Kirsty and {Zheng}, Weikang},
        title = "{Host Galaxies of Type Ic and Broad-lined Type Ic Supernovae from the Palomar Transient Factory: Implications for Jet Production}",
      journal = {\apj},
         year = 2020,
        month = apr,
       volume = {892},
       number = {2},
          eid = {153},
        pages = {153},
          doi = {10.3847/1538-4357/ab4185},
archivePrefix = {arXiv},
       eprint = {1901.00872},
 primaryClass = {astro-ph.HE},
       adsurl = {https://ui.adsabs.harvard.edu/abs/2020ApJ...892..153M}
}

@ARTICLE{2001PhRvL..87q1102M,
       author = {{M{\'e}sz{\'a}ros}, Peter and {Waxman}, Eli},
        title = "{TeV Neutrinos from Successful and Choked Gamma-Ray Bursts}",
      journal = {\prl},
         year = 2001,
        month = oct,
       volume = {87},
       number = {17},
          eid = {171102},
        pages = {171102},
          doi = {10.1103/PhysRevLett.87.171102},
archivePrefix = {arXiv},
       eprint = {astro-ph/0103275},
 primaryClass = {astro-ph},
       adsurl = {https://ui.adsabs.harvard.edu/abs/2001PhRvL..87q1102M}
}

@ARTICLE{2014ARA&A..52..415M,
       author = {{Madau}, Piero and {Dickinson}, Mark},
        title = "{Cosmic Star-Formation History}",
      journal = {\araa},
         year = 2014,
        month = aug,
       volume = {52},
        pages = {415-486},
          doi = {10.1146/annurev-astro-081811-125615},
archivePrefix = {arXiv},
       eprint = {1403.0007},
 primaryClass = {astro-ph.CO},
       adsurl = {https://ui.adsabs.harvard.edu/abs/2014ARA&A..52..415M}
}

@ARTICLE{2022LRR....25....1M,
       author = {{Mandel}, Ilya and {Broekgaarden}, Floor S.},
        title = "{Rates of compact object coalescences}",
      journal = {Living Reviews in Relativity},
         year = 2022,
        month = dec,
       volume = {25},
       number = {1},
          eid = {1},
        pages = {1},
          doi = {10.1007/s41114-021-00034-3},
archivePrefix = {arXiv},
       eprint = {2107.14239},
 primaryClass = {astro-ph.HE},
       adsurl = {https://ui.adsabs.harvard.edu/abs/2022LRR....25....1M}
}

@ARTICLE{2022ApJ...932...10G,
       author = {{Ghirlanda}, Giancarlo and {Salvaterra}, Ruben},
        title = "{The Cosmic History of Long Gamma-Ray Bursts}",
      journal = {\apj},
         year = 2022,
        month = jun,
       volume = {932},
       number = {1},
          eid = {10},
        pages = {10},
          doi = {10.3847/1538-4357/ac6e43},
       adsurl = {https://ui.adsabs.harvard.edu/abs/2022ApJ...932...10G}
}

@ARTICLE{1974ApJ...192L.145L,
       author = {{Lattimer}, J.~M. and {Schramm}, D.~N.},
        title = "{Black-Hole-Neutron-Star Collisions}",
      journal = {\apjl},
         year = 1974,
        month = sep,
       volume = {192},
        pages = {L145},
          doi = {10.1086/181612},
       adsurl = {https://ui.adsabs.harvard.edu/abs/1974ApJ...192L.145L}
}

@ARTICLE{2021RvMP...93a5002C,
       author = {{Cowan}, John J. and {Sneden}, Christopher and {Lawler}, James E. and {Aprahamian}, Ani and {Wiescher}, Michael and {Langanke}, Karlheinz and {Mart{\'\i}nez-Pinedo}, Gabriel and {Thielemann}, Friedrich-Karl},
        title = "{Origin of the heaviest elements: The rapid neutron-capture process}",
      journal = {Reviews of Modern Physics},
         year = 2021,
        month = jan,
       volume = {93},
       number = {1},
          eid = {015002},
        pages = {015002},
          doi = {10.1103/RevModPhys.93.015002},
archivePrefix = {arXiv},
       eprint = {1901.01410},
 primaryClass = {astro-ph.HE},
       adsurl = {https://ui.adsabs.harvard.edu/abs/2021RvMP...93a5002C}
}

@ARTICLE{2025ApJ...984L..29P,
       author = {{Patel}, Anirudh and {Metzger}, Brian D. and {Cehula}, Jakub and {Burns}, Eric and {Goldberg}, Jared A. and {Thompson}, Todd A.},
        title = "{Direct Evidence for r-process Nucleosynthesis in Delayed MeV Emission from the SGR 1806─20 Magnetar Giant Flare}",
      journal = {\apjl},
         year = 2025,
        month = may,
       volume = {984},
       number = {1},
          eid = {L29},
        pages = {L29},
          doi = {10.3847/2041-8213/adc9b0},
archivePrefix = {arXiv},
       eprint = {2501.09181},
 primaryClass = {astro-ph.HE},
       adsurl = {https://ui.adsabs.harvard.edu/abs/2025ApJ...984L..29P}
}

@ARTICLE{2019ApJ...875..106C,
       author = {{C{\^o}t{\'e}}, Benoit and {Eichler}, Marius and {Arcones}, Almudena and {Hansen}, Camilla J. and {Simonetti}, Paolo and {Frebel}, Anna and {Fryer}, Chris L. and {Pignatari}, Marco and {Reichert}, Moritz and {Belczynski}, Krzysztof and {Matteucci}, Francesca},
        title = "{Neutron Star Mergers Might Not Be the Only Source of r-process Elements in the Milky Way}",
      journal = {\apj},
         year = 2019,
        month = apr,
       volume = {875},
       number = {2},
          eid = {106},
        pages = {106},
          doi = {10.3847/1538-4357/ab10db},
archivePrefix = {arXiv},
       eprint = {1809.03525},
 primaryClass = {astro-ph.HE},
       adsurl = {https://ui.adsabs.harvard.edu/abs/2019ApJ...875..106C}
}

@ARTICLE{2011NatGe...4..647K,
       author = {{Kamland Collaboration} and {Gando}, A. and {Gando}, Y. and {Ichimura}, K. and {Ikeda}, H. and {Inoue}, K. and {Kibe}, Y. and {Kishimoto}, Y. and {Koga}, M. and {Minekawa}, Y. and {Mitsui}, T. and {Morikawa}, T. and {Nagai}, N. and {Nakajima}, K. and {Nakamura}, K. and {Narita}, K. and {Shimizu}, I. and {Shimizu}, Y. and {Shirai}, J. and {Suekane}, F. and {Suzuki}, A. and {Takahashi}, H. and {Takahashi}, N. and {Takemoto}, Y. and {Tamae}, K. and {Watanabe}, H. and {Xu}, B.~D. and {Yabumoto}, H. and {Yoshida}, H. and {Yoshida}, S. and {Enomoto}, S. and {Kozlov}, A. and {Murayama}, H. and {Grant}, C. and {Keefer}, G. and {Piepke}, A. and {Banks}, T.~I. and {Bloxham}, T. and {Detwiler}, J.~A. and {Freedman}, S.~J. and {Fujikawa}, B.~K. and {Han}, K. and {Kadel}, R. and {O'Donnell}, T. and {Steiner}, H.~M. and {Dwyer}, D.~A. and {McKeown}, R.~D. and {Zhang}, C. and {Berger}, B.~E. and {Lane}, C.~E. and {Maricic}, J. and {Miletic}, T. and {Batygov}, M. and {Learned}, J.~G. and {Matsuno}, S. and {Sakai}, M. and {Horton-Smith}, G.~A. and {Downum}, K.~E. and {Gratta}, G. and {Tolich}, K. and {Efremenko}, Y. and {Perevozchikov}, O. and {Karwowski}, H.~J. and {Markoff}, D.~M. and {Tornow}, W. and {Heeger}, K.~M. and {Decowski}, M.~P.},
        title = "{Partial radiogenic heat model for Earth revealed by geoneutrino measurements}",
      journal = {Nature Geoscience},
         year = 2011,
        month = sep,
       volume = {4},
       number = {9},
        pages = {647-651},
          doi = {10.1038/ngeo1205},
       adsurl = {https://ui.adsabs.harvard.edu/abs/2011NatGe...4..647K}
}

@ARTICLE{2014Icar..243..274F,
       author = {{Frank}, Elizabeth A. and {Meyer}, Bradley S. and {Mojzsis}, Stephen J.},
        title = "{A radiogenic heating evolution model for cosmochemically Earth-like exoplanets}",
      journal = {\icarus},
         year = 2014,
        month = nov,
       volume = {243},
        pages = {274-286},
          doi = {10.1016/j.icarus.2014.08.031},
       adsurl = {https://ui.adsabs.harvard.edu/abs/2014Icar..243..274F}
}

@ARTICLE{2015ApJ...806..139U,
       author = {{Unterborn}, Cayman T. and {Johnson}, Jennifer A. and {Panero}, Wendy R.},
        title = "{Thorium Abundances in Solar Twins and Analogs: Implications for the Habitability of Extrasolar Planetary Systems}",
      journal = {\apj},
         year = 2015,
        month = jun,
       volume = {806},
       number = {1},
          eid = {139},
        pages = {139},
          doi = {10.1088/0004-637X/806/1/139},
archivePrefix = {arXiv},
       eprint = {1505.00280},
 primaryClass = {astro-ph.EP},
       adsurl = {https://ui.adsabs.harvard.edu/abs/2015ApJ...806..139U}
}

@ARTICLE{2020ApJ...903L..37N,
       author = {{Nimmo}, Francis and {Primack}, Joel and {Faber}, S.~M. and {Ramirez-Ruiz}, Enrico and {Safarzadeh}, Mohammadtaher},
        title = "{Radiogenic Heating and Its Influence on Rocky Planet Dynamos and Habitability}",
      journal = {\apjl},
         year = 2020,
        month = nov,
       volume = {903},
       number = {2},
          eid = {L37},
        pages = {L37},
          doi = {10.3847/2041-8213/abc251},
archivePrefix = {arXiv},
       eprint = {2011.04791},
 primaryClass = {astro-ph.EP},
       adsurl = {https://ui.adsabs.harvard.edu/abs/2020ApJ...903L..37N}
}

@ARTICLE{2025arXiv250709778B,
       author = {{Burns}, Eric and {Andrews}, Jennifer and {Szabo}, Robert and {Cenko}, Brad and {O'Brien}, Paul and {Stevance}, Heloise and {Roederer}, Ian and {Elowitz}, Mark and {Sharan Salafia}, Om and {Fossati}, Luca and {Karovska}, Margarita and {Lee}, Eunjeong and {Nelemans}, Gijs and {Andreoni}, Igor and {D'Ammando}, Filippo and {Nalamwar}, Pranav and {O'Connor}, Brendan and {Hosseinzadeh}, Griffin and {Neights}, Eliza and {Takacs}, Endre and {Soares-Furtado}, Melinda and {Babiuc Hamilton}, Maria and {Anguiano}, Borja and {Blondin}, St{\'e}phane and {Soboczenski}, Frank and {Shah}, Shivani},
        title = "{The Heavy Element Enrichment History of the Universe from Neutron Star Mergers with Habitable Worlds Observatory}",
      journal = {arXiv e-prints},
         year = 2025,
        month = jul,
          eid = {arXiv:2507.09778},
        pages = {arXiv:2507.09778},
          doi = {10.48550/arXiv.2507.09778},
archivePrefix = {arXiv},
       eprint = {2507.09778},
 primaryClass = {astro-ph.HE},
       adsurl = {https://ui.adsabs.harvard.edu/abs/2025arXiv250709778B}
}

@ARTICLE{2020LRR....23....4B,
       author = {{Burns}, Eric},
        title = "{Neutron star mergers and how to study them}",
      journal = {Living Reviews in Relativity},
         year = 2020,
        month = dec,
       volume = {23},
       number = {1},
          eid = {4},
        pages = {4},
          doi = {10.1007/s41114-020-00028-7},
archivePrefix = {arXiv},
       eprint = {1909.06085},
 primaryClass = {astro-ph.HE},
       adsurl = {https://ui.adsabs.harvard.edu/abs/2020LRR....23....4B}
}

@ARTICLE{2018PhRvL.121p1101A,
       author = {{Abbott}, B.~P. and {Abbott}, R. and {Abbott}, T.~D. and {Acernese}, F. and {Ackley}, K. and {Adams}, C. and {Adams}, T. and {Addesso}, P. and {Adhikari}, R.~X. and {Adya}, V.~B. and {Affeldt}, C. and {Agarwal}, B. and {Agathos}, M. and {Agatsuma}, K. and {Aggarwal}, N. and {Aguiar}, O.~D. and {Aiello}, L. and {Ain}, A. and {Ajith}, P. and {Allen}, B. and {Allen}, G. and {Allocca}, A. and {Aloy}, M.~A. and {Altin}, P.~A. and {Amato}, A. and {Ananyeva}, A. and {Anderson}, S.~B. and {Anderson}, W.~G. and {Angelova}, S.~V. and {Antier}, S. and {Appert}, S. and {Arai}, K. and {Araya}, M.~C. and {Areeda}, J.~S. and {Ar{\`e}ne}, M. and {Arnaud}, N. and {Arun}, K.~G. and {Ascenzi}, S. and {Ashton}, G. and {Ast}, M. and {Aston}, S.~M. and {Astone}, P. and {Atallah}, D.~V. and {Aubin}, F. and {Aufmuth}, P. and {Aulbert}, C. and {AultONeal}, K. and {Austin}, C. and {Avila-Alvarez}, A. and {Babak}, S. and {Bacon}, P. and {Badaracco}, F. and {Bader}, M.~K.~M. and {Bae}, S. and {Baker}, P.~T. and {Baldaccini}, F. and {Ballardin}, G. and {Ballmer}, S.~W. and {Banagiri}, S. and {Barayoga}, J.~C. and {Barclay}, S.~E. and {Barish}, B.~C. and {Barker}, D. and {Barkett}, K. and {Barnum}, S. and {Barone}, F. and {Barr}, B. and {Barsotti}, L. and {Barsuglia}, M. and {Barta}, D. and {Bartlett}, J. and {Bartos}, I. and {Bassiri}, R. and {Basti}, A. and {Batch}, J.~C. and {Bawaj}, M. and {Bayley}, J.~C. and {Bazzan}, M. and {B{\'e}csy}, B. and {Beer}, C. and {Bejger}, M. and {Belahcene}, I. and {Bell}, A.~S. and {Beniwal}, D. and {Bensch}, M. and {Berger}, B.~K. and {Bergmann}, G. and {Bernuzzi}, S. and {Bero}, J.~J. and {Berry}, C.~P.~L. and {Bersanetti}, D. and {Bertolini}, A. and {Betzwieser}, J. and {Bhandare}, R. and {Bilenko}, I.~A. and {Bilgili}, S.~A. and {Billingsley}, G. and {Billman}, C.~R. and {Birch}, J. and {Birney}, R. and {Birnholtz}, O. and {Biscans}, S. and {Biscoveanu}, S. and {Bisht}, A. and {Bitossi}, M. and {Bizouard}, M.~A. and {Blackburn}, J.~K. and {Blackman}, J. and {Blair}, C.~D. and {Blair}, D.~G. and {Blair}, R.~M. and {Bloemen}, S. and {Bock}, O. and {Bode}, N. and {Boer}, M. and {Boetzel}, Y. and {Bogaert}, G. and {Bohe}, A. and {Bondu}, F. and {Bonilla}, E. and {Bonnand}, R. and {Booker}, P. and {Boom}, B.~A. and {Booth}, C.~D. and {Bork}, R. and {Boschi}, V. and {Bose}, S. and {Bossie}, K. and {Bossilkov}, V. and {Bosveld}, J. and {Bouffanais}, Y. and {Bozzi}, A. and {Bradaschia}, C. and {Brady}, P.~R. and {Bramley}, A. and {Branchesi}, M. and {Brau}, J.~E. and {Briant}, T. and {Brighenti}, F. and {Brillet}, A. and {Brinkmann}, M. and {Brisson}, V. and {Brockill}, P. and {Brooks}, A.~F. and {Brown}, D.~D. and {Brunett}, S. and {Buchanan}, C.~C. and {Buikema}, A. and {Bulik}, T. and {Bulten}, H.~J. and {Buonanno}, A. and {Buskulic}, D. and {Buy}, C. and {Byer}, R.~L. and {Cabero}, M. and {Cadonati}, L. and {Cagnoli}, G. and {Cahillane}, C. and {Calder{\'o}n Bustillo}, J. and {Callister}, T.~A. and {Calloni}, E. and {Camp}, J.~B. and {Canepa}, M. and {Canizares}, P. and {Cannon}, K.~C. and {Cao}, H. and {Cao}, J. and {Capano}, C.~D. and {Capocasa}, E. and {Carbognani}, F. and {Caride}, S. and {Carney}, M.~F. and {Carullo}, G. and {Casanueva Diaz}, J. and {Casentini}, C. and {Caudill}, S. and {Cavagli{\`a}}, M. and {Cavalier}, F. and {Cavalieri}, R. and {Cella}, G. and {Cepeda}, C.~B. and {Cerd{\'a}-Dur{\'a}n}, P. and {Cerretani}, G. and {Cesarini}, E. and {Chaibi}, O. and {Chamberlin}, S.~J. and {Chan}, M. and {Chao}, S. and {Charlton}, P. and {Chase}, E. and {Chassande-Mottin}, E. and {Chatterjee}, D. and {Chatziioannou}, K. and {Cheeseboro}, B.~D. and {Chen}, H.~Y. and {Chen}, X. and {Chen}, Y. and {Cheng}, H.-P. and {Chia}, H.~Y. and {Chincarini}, A.},
        title = "{GW170817: Measurements of Neutron Star Radii and Equation of State}",
      journal = {\prl},
         year = 2018,
        month = oct,
       volume = {121},
       number = {16},
          eid = {161101},
        pages = {161101},
          doi = {10.1103/PhysRevLett.121.161101},
archivePrefix = {arXiv},
       eprint = {1805.11581},
 primaryClass = {gr-qc},
       adsurl = {https://ui.adsabs.harvard.edu/abs/2018PhRvL.121p1101A}
}

@ARTICLE{2017ApJ...850L..19M,
       author = {{Margalit}, Ben and {Metzger}, Brian D.},
        title = "{Constraining the Maximum Mass of Neutron Stars from Multi-messenger Observations of GW170817}",
      journal = {\apjl},
         year = 2017,
        month = dec,
       volume = {850},
       number = {2},
          eid = {L19},
        pages = {L19},
          doi = {10.3847/2041-8213/aa991c},
archivePrefix = {arXiv},
       eprint = {1710.05938},
 primaryClass = {astro-ph.HE},
       adsurl = {https://ui.adsabs.harvard.edu/abs/2017ApJ...850L..19M}
}

@ARTICLE{1986Natur.323..310S,
       author = {{Schutz}, B.~F.},
        title = "{Determining the Hubble constant from gravitational wave observations}",
      journal = {\nat},
         year = 1986,
        month = sep,
       volume = {323},
       number = {6086},
        pages = {310-311},
          doi = {10.1038/323310a0},
       adsurl = {https://ui.adsabs.harvard.edu/abs/1986Natur.323..310S}
}

@ARTICLE{2020CQGra..37v5008S,
       author = {{Sun}, Ling and {Goetz}, Evan and {Kissel}, Jeffrey S. and {Betzwieser}, Joseph and {Karki}, Sudarshan and {Viets}, Aaron and {Wade}, Madeline and {Bhattacharjee}, Dripta and {Bossilkov}, Vladimir and {Covas}, Pep B. and {Datrier}, Laurence E.~H. and {Gray}, Rachel and {Kandhasamy}, Shivaraj and {Lecoeuche}, Yannick K. and {Mendell}, Gregory and {Mistry}, Timesh and {Payne}, Ethan and {Savage}, Richard L. and {Weinstein}, Alan J. and {Aston}, Stuart and {Buikema}, Aaron and {Cahillane}, Craig and {Driggers}, Jenne C. and {Dwyer}, Sheila E. and {Kumar}, Rahul and {Urban}, Alexander},
        title = "{Characterization of systematic error in Advanced LIGO calibration}",
      journal = {Classical and Quantum Gravity},
         year = 2020,
        month = nov,
       volume = {37},
       number = {22},
          eid = {225008},
        pages = {225008},
          doi = {10.1088/1361-6382/abb14e},
archivePrefix = {arXiv},
       eprint = {2005.02531},
 primaryClass = {astro-ph.IM},
       adsurl = {https://ui.adsabs.harvard.edu/abs/2020CQGra..37v5008S}
}

@article{zimmermann2009iodine,
  title={Iodine deficiency},
  author={Zimmermann, Michael B},
  journal={Endocrine reviews},
  volume={30},
  number={4},
  pages={376--408},
  year={2009},
  publisher={Oxford University Press}
}

\end{document}